\pdfoutput=1
\documentclass[acmsmall,screen]{acmart}
\usepackage[T1]{fontenc}
\usepackage[utf8]{inputenc}
\usepackage{enumitem}
\usepackage{amsmath,amsfonts}
\usepackage{algorithmic}
\usepackage{array}
\usepackage{natbib}
\usepackage{textcomp}
\usepackage{stfloats}
\usepackage{url}
\usepackage{verbatim}
\usepackage{graphicx}
\usepackage{balance}
\usepackage{adjustbox}
\usepackage{booktabs}
\usepackage{multirow}
\usepackage{threeparttable}
\usepackage{arydshln}
\usepackage{tcolorbox}
\usepackage{soul}
\usepackage{fontawesome}
\usepackage{makecell}
\usepackage{colortbl}
\usepackage{siunitx}
\usepackage{microtype}
\usepackage{tikz}
\usepackage{aecompl}
\usepackage[normalem]{ulem}
\usepackage{hyperref}
\usepackage{subcaption}

\newcommand{\TECH}{\textit{RLReviewer}}
\newcommand{\Design}{\noindent \uline{\textbf{\textit{Process:}}}}
\newcommand{\ResultAndAnalysis}{\noindent \uline{\textbf{\textit{Results:}}}}
\definecolor{awesome}{rgb}{0.0, 0.2, 0.6}

\acmJournal{JACM}
\acmArticle{111}

\setcopyright{acmcopyright}

\begin{document}

\title{RLReviewer: Structured Code Review Comment Generation with Verification-Guided Reinforcement Learning}

\author{Junji Yu}
\affiliation{
  \institution{School of Computer Software, Tianjin University}
  \city{Tianjin}
  \country{China}
}
\email{junjiyu@tju.edu.cn}

\author{Dong Wang}
\authornote{Corresponding Author}
\affiliation{
  \institution{School of Computer Software, Tianjin University}
  \city{Tianjin}
  \country{China}
}
\email{dong\_w@tju.edu.cn}

\author{Shuochuan Li}
\affiliation{
  \institution{School of Computer Software, Tianjin University}
  \city{Tianjin}
  \country{China}
}
\email{lishuochuan@tju.edu.cn}

\author{Tao Xiao}
\affiliation{
  \institution{Kyushu University}
  \city{Fukuoka}
  \country{Japan}
}
\email{xiao@ait.kyushu-u.ac.jp}

\author{Yanjie Jiang}
\affiliation{
  \institution{School of Computer Software, Tianjin University}
  \city{Tianjin}
  \country{China}
}
\email{yanjiejiang@tju.edu.cn}

\author{Junjie Chen}
\affiliation{
  \institution{School of Computer Software, Tianjin University}
  \city{Tianjin}
  \country{China}
}
\email{junjiechen@tju.edu.cn}

\begin{abstract}
Code review is a fundamental practice in modern software development, yet generating high-quality review comments remains labor-intensive.
Existing approaches leveraging pre-trained and large language models show promise but are often limited by noisy supervision and direct code-to-comment formulations that leave key review decisions implicit, reducing interpretability and practical usefulness.
In this paper, we propose \TECH{}, a reinforcement learning (RL)–based framework that models automated code review as a structured, multi-stage decision-making process.
\TECH{} constructs rule-grounded review supervision by enriching diff-based representations with function-level context and explicitly categorizing review comments into explicit rules.
It then initializes an LLM via supervised fine-tuning to acquire foundational knowledge, followed by verification-guided RL optimized through Group Sequence Policy Optimization.
A multi-dimensional reward jointly evaluates code localization accuracy, rule categorization correctness, and comment quality.
Experiments on the CodeReviewer benchmark show that \TECH{} consistently outperforms state-of-the-art LLMs and specialized code review approaches across all metrics.
Further analyses demonstrate robust performance across different rule categories and highlight the benefit of combining syntactic and semantic signals in reward design.
Human and LLM-assisted evaluation confirms that \TECH{} produces review comments that are more accurate, readable, and relevant to developers, demonstrating the effectiveness of structured and interpretable RL for automated code review.
\end{abstract}




\maketitle

\section{Introduction}
\label{sec:introduction}

In modern software development, collaborative practices in both industrial and open-source settings have established code review as a cornerstone to ensure software quality and long-term maintainability~\cite{mcintosh2014impact, morales2015code, mcintosh2016empirical, wang2021can,wang2021understanding}.
Typically, a developer submits a code change request, after which reviewers assess the proposed changes for functional correctness, adherence to coding standards, and potential defects, iterating through revisions until the changes are approved and integrated.
To alleviate substantial human effort, automated code review comment generation has emerged as an important research direction, aiming to automatically produce high-quality and context-aware feedback that can assist human reviewers or guide developers in improving their code~\cite{li2022automating, cihan2025automated}.

In recent years, substantial progress has been made in automated code review comment generation with the advent of pre-trained language models (PLMs) and large language models (LLMs)~\cite{tufano2022using,li2022automating, lu2023llama, haider2024prompting, pornprasit2024fine, zhang2025laura}.
Early work based on PLMs, such as CodeReviewer~\cite{li2022automating}, extends the T5 architecture by introducing multiple domain-specific pre-training objectives over a large-scale GitHub corpus, enabling the model to capture complex relationships between code changes and human-written review comments. However, these PLM-based approaches typically rely on large volumes of high-quality annotated data
and often exhibit limited generalization across projects~\cite{sghaier2025harnessing}.
Motivated by these limitations, recent research has increasingly shifted to LLM-based approaches~\cite{lu2023llama, haider2024prompting, pornprasit2024fine, zhang2025laura}, which benefit from stronger code understanding and broader generalization capabilities.
To adapt LLMs to the complexity of the code review process for generating review comments, most existing approaches employ fine-tuning paradigms~\cite{lu2023llama, haider2024prompting, pornprasit2024fine}.
For example, LLaMA-Reviewer~\cite{lu2023llama} adopts Parameter-Efficient Fine-Tuning (PEFT) techniques to tailor LLMs for automated code review, achieving performance comparable to specialized models while substantially reducing training cost.
In contrast, CodeAgent~\cite{tang2024codeagent} proposes a multi-agent LLM framework that coordinates specialized agents to perform diverse code review tasks, while
LAURA~\cite{zhang2025laura} proposes a knowledge-augmented and context-aware framework for generating more informative review comments.
Meanwhile, CRScore++~\cite{kapadnis2025crscore++} and CoRAL~\cite{sghaier2025leveraging} further explore preference-based and reinforcement learning (RL) optimization for review comment generation.

Despite notable progress, existing approaches remain constrained by two fundamental and orthogonal limitations.
First, current learning-based approaches are bottlenecked by noisy and weak supervision. Most approaches are trained on raw review data mined directly from software repositories, where review comments are only loosely aligned with code changes and frequently contain irrelevant, informal, or poorly structured content.
A recent empirical study~\cite{turzo2024what} reports that 32\% of the comments in the widely used CodeReviewer benchmark~\cite{li2022automating} remain noisy, encompassing vague or difficult-to-interpret feedback and comments that mainly seek clarification rather than offering actionable suggestions for improving the code.
This noise weakens the training signal and undermines model robustness~\cite{sghaier2025harnessing,tufano2024code}, causing models to internalize and sometimes reproduce low-quality reviewing behaviors~\cite{liu2025too}.
As a result, the generated comments often provide limited practical value to developers~\cite{tufano2024code,turzo2024what}.
Second, existing approaches generally formulate code review comment generation as an end-to-end mapping from a code change to a natural-language comment, leaving the underlying review process implicit.
Under the predominant supervised fine-tuning (SFT) paradigm, these approaches optimize the token-level likelihood of reference sequences without explicitly modeling or evaluating the intermediate judgments that lead to a review comment.
Recent RL-based approaches introduce stronger reward signals, but still primarily optimize the generated comment as a whole.
Consequently, code review remains a one-pass generation task in which the reasoning behind the final comment is neither explicitly represented nor directly optimized.
This limits the interpretability of generated reviews and provides little insight into how the model arrives at its judgment.

To address these limitations, we propose \textbf{\TECH{}}, a structured, task-specific RL formulation that explicitly models and jointly optimizes the decisions underlying code review. Specifically, \TECH{} decomposes review comment generation into three interdependent tasks: code localization, review-rule categorization, and comment generation.
This decomposition reflects the practical review process of identifying suspicious code, determining the corresponding concern, and communicating actionable feedback.
It naturally motivates RL, which directly optimizes task-level criteria associated with these explicit review decisions and the final comment, beyond the token-level imitation of SFT.
\TECH{} consists of two modules:
\begin{itemize}
    \item \textbf{Rule-Grounded Review Supervision Construction}.
    In the first stage, \TECH{} constructs a high-fidelity training corpus from a large-scale established benchmark by enriching standard diff representations with review comments that are precisely aligned to specific code lines.
    To mitigate the loss of contextual information inherent in diff-based representations, \TECH{} employs static analysis to extract the complete set of surrounding functions for each change, thereby providing structurally and semantically rich context.
    Furthermore, \TECH{} leverages an LLM to refine raw human-written review comments by categorizing them according to predefined code review rules spanning four dimensions (i.e., security vulnerabilities, code defects, maintainability and readability, and performance issues), producing rule-aware supervision signals.
    \item \textbf{Verification-Guided Reinforcement Learning}.
    In this stage, \TECH{} adopts a verifica\-tion-guided training paradigm applied to the LLM.
    \TECH{} first initializes the LLM via SFT to acquire foundational code review knowledge.
    \TECH{} then introduces an RL phase driven by a verifiable, multi-dimensional reward function, optimized using the Group Sequence Policy Optimization (GSPO)~\cite{zheng2025group} algorithm.
    This reward explicitly evaluates
        (i) the accuracy of commented code line localization,
        (ii) the correctness of the code review rule categorization,
        and (iii) the quality of the generated comments, with joint consideration of surface-level syntactic quality and semantic similarity as complementary signals.
    By explicitly rewarding task-specific intermediate decisions together with final comment quality, this training strategy enables the LLM to internalize structured code review reasoning beyond token-level imitation.
\end{itemize}

To evaluate the effectiveness of \TECH{}, we formulate three research questions that systematically examine its performance and design choices.
RQ1 compares \TECH{} against two categories of state-of-the-art baselines, general-purpose LLMs and customized code review approaches, under a unified evaluation setting.
RQ2 investigates the impact of verification-guided RL and different reward designs, aiming to understand how RL optimization and reward composition influence review quality.
RQ3 conducts a rigorous human and LLM-assisted evaluation to assess the practical usefulness of review comments generated by \TECH{} in comparison with existing approaches.
We perform extensive large-scale experiments on the widely used CodeReviewer benchmark~\cite{li2022automating}.
The results show that \TECH{} consistently outperforms all baselines across all evaluation metrics, achieving relative improvements ranging from 9.46\% to 9,472.22\% in Location accuracy, from 10.96\% to 1,888.34\% in Rule accuracy, from 16.63\% to 163.34\% in BLEU, and from 15.70\% to 182.01\% in SentenceBERT.
Further analysis demonstrates that \TECH{} delivers strong and consistent performance across rule dimensions and evaluation metrics.
Compared with the baselines, \TECH{} achieves a SentenceBERT score of 51.67 on the Security Vulnerability dimension, corresponding to an 8.13\% improvement, and attains a Rule accuracy of 32.44\% on the Code Defect dimension, representing a 17.82\% improvement.
For Maintainability and Readability, \TECH{} reaches a SentenceBERT score of 49.27, yielding a 19.94\% improvement, while for Performance Issue it improves BLEU to 11.24, achieving a 17.72\% improvement.
Analysis in RQ2 demonstrates that jointly incorporating syntactic and semantic sentence-level signals in the reward function leads to more balanced review comment generation, improving BLEU by at least 6.41\% over semantic-only rewards and SentenceBERT by 6.82\% over syntactic-only rewards; moreover, \TECH{} consistently outperforms multi-task SFT with aligned objective weights across all four metrics, with relative gains ranging from 4.12\% to 22.06\%.
The human and LLM-assisted evaluation of 1,920 generated comments from 384 sampled instances (384 comments per approach) confirms that \TECH{} produces review comments that are more helpful to developers, exhibiting higher readability, higher accuracy, and better alignment with the intended rule categories.
Furthermore, evaluation on a temporally independent unseen dataset demonstrates that \TECH{} consistently outperforms existing approaches across both automatic metrics and LLM-assisted evaluation, providing additional evidence of its generalizability to previously unseen code review data.

\smallskip
\noindent
\textbf{Contributions.}
Our contributions are threefold:
(i) We introduce a high-fidelity dataset curation pipeline that transforms noisy, weakly aligned review data into rule-aware supervision by integrating static analysis and LLM-based comment refinement.
(ii) We propose a verification-guided reinforcement learning framework for structured code review reasoning, which jointly optimizes code localization, review-rule categorization, and comment generation through multi-dimensional verifiable rewards.
(iii) We conduct extensive empirical evaluations across automatic metrics, human assessments, and LLM-assisted evaluation, demonstrating that \TECH{} consistently surpasses existing baselines in both accuracy and practical usefulness.
To facilitate future research, we have made our replication package publicly available~\cite{rlreviewer_replication_package}.

\section{Background and Related Work}
\label{sec:terminology}
This section reviews the background and related work on RL, RL for software engineering, and code review automation.

\subsection{Reinforcement Learning}
RL formulates decision-making as a Markov Decision Process (MDP), where an agent interacts with an environment to learn a policy that maximizes cumulative reward~\cite{murphy2024reinforcement, wang2025survey}. At each time step, the agent observes a state, takes an action, transitions to a new state, and receives a reward, with the objective of maximizing the expected discounted return. RL approaches are commonly categorized into value-based, policy-based, and model-based approaches. Value-based approaches, such as Q-learning~\cite{watkins1992q}, learn action-value functions to guide decision-making, while policy-based approaches, such as Proximal Policy Optimization (PPO)~\cite{schulman2017proximal}, directly optimize the policy. Model-based approaches further incorporate an explicit model of the environment dynamics to enable planning and improve sample efficiency~\cite{m2023model}.

With the rapid advancement of LLMs, a range of RL techniques have been adapted to further enhance their capabilities~\cite{bai2022training, rafailov2023direct, shao2024deepseekmath, zheng2025group}.
Prior work applies reinforcement learning from human feedback (RLHF)~\cite{bai2022training}, which combines preference modeling with iterative policy optimization to align LLMs with human notions of helpfulness and harmlessness, leading to improved robustness and performance across diverse NLP tasks~\cite{chowdhary2020natural}.
More recently, Direct Preference Optimization (DPO)~\cite{rafailov2023direct} has been proposed as a simpler and more stable alternative to RLHF, eliminating explicit reward modeling and reducing computational overhead while achieving competitive or superior performance. DeepSeekMath~\cite{shao2024deepseekmath} introduces a math-specialized LLM trained with curated data and Group Relative Policy Optimization (GRPO), which enhances mathematical reasoning while reducing the memory cost of standard PPO. Building on this line of work, Group Sequence Policy Optimization (GSPO)~\cite{zheng2025group} further improves training stability and efficiency by performing sequence-level optimization instead of token-level importance sampling.

\subsection{Reinforcement Learning for Software Engineering}

Inspired by these successes, researchers have applied RL to software engineering tasks~\cite{emam2015test, spieker2017reinforcement,chen2020enhanced, chen2023compiler, ran2023badge, tu2024isolating, yu2024effective, li2024ircoco, wang2025survey}, spanning software quality assurance~\cite{emam2015test,spieker2017reinforcement,chen2020enhanced, ran2023badge, yu2024effective,tu2024isolating}, software development~\cite{wang2020reinforcement, shi2023machine}, and software maintenance~\cite{ding2023tracediag,zhang2023automatically}.
For example, RecBi~\cite{chen2020enhanced} is an RL–guided compiler bug isolation approach that uses structural mutations to generate effective passing test programs, enabling precise ranking of suspicious compiler files and substantially outperforming existing approaches on real GCC and LLVM bugs.
Badge~\cite{ran2023badge} introduces a hierarchical multi-armed bandit model that jointly estimates the exploration value and exploration diversity of UI events, enabling more effective prioritization during automated mobile app UI testing and substantially improving code coverage and crash detection over state-of-the-art tools.
SolcTrans~\cite{shi2023machine} is an automated translation tool for Solidity smart contracts that uses RL to guide a Probabilistic Context-Free Grammar (PCFG)-based syntax synthesizer, which generates fine-grained in-line comments by leveraging the AST and formal grammar of the source code.
TraceDiag~\cite{ding2023tracediag} is an end-to-end root cause analysis (RCA) framework that uses RL to learn an interpretable, adaptive pruning policy for service dependency graphs, significantly improving RCA efficiency and accuracy in large-scale microservice systems.

More recently, RL has been integrated with LLMs to further advance software engineering applications~\cite{wang2025survey}.
CovRL~\cite{eom2024fuzzing} combines LLMs with RL from coverage feedback to guide fuzzing for JavaScript interpreters.
To mitigate the limited intrinsic understanding of semantic and logical structures in unit test generation, TestCTRL~\cite{zhang2025automated} integrates chain-of-thought prompting with RL to optimize LLM behavior. RRG~\cite{gao2024preference} introduces an RL-based code refactorer that dynamically optimizes retrieved code for retrieval-augmented code generation, while RLCoder~\cite{wang2025rlcoder} proposes an RL framework for repository-level code completion that autonomously learns to retrieve useful context without labeled data. QEDCartographer~\cite{sanchez2025qedcartographer} further combines SFT and RL to address sparse rewards in automated proof synthesis, achieving substantial improvements in proof length and search efficiency.
Vul-R2~\cite{wen2025vul} demonstrates the effectiveness of curriculum-based RL with verifiable rewards for automatic vulnerability repair by enabling domain-aware reasoning and improved training feedback.

Across these applications, reward design remains challenging, since direct correctness feedback is often incomplete or unavailable, and multiple outputs may be considered valid~\cite{wang2025survey}.
Consequently, prior studies have commonly constructed rewards from task-specific signals, including static-analysis feedback, label-based correctness, reference-based similarity metrics, and other partially verifiable indicators.
For smart-contract repair, RLRep~\cite{guo2024smart} combines compilation outcomes, static-analysis feedback, code entropy, and code similarity as reward signals.
For vulnerability detection, ProRLearn~\cite{ren2024prorlearn} defines a correctness reward based on agreement between predicted and ground-truth vulnerability labels.
For pull-request description generation, \citet{liu2019automatic} employ ROUGE-L as a sequence-level reward, allowing the model to optimize a flexible reference-based metric.
These studies demonstrate how available task-specific signals can operationalize optimization objectives when a complete correctness oracle is unavailable.
Code review faces similar constraints, where review comments are not directly executable, and the same code change may admit multiple valid comments.
Inspired by prior reward designs, \TECH{} constructs task-specific rewards around three interdependent code-review tasks: code localization, review-rule categorization, and comment generation.
By associating each task with explicit feedback, \TECH{} jointly optimizes the underlying review decisions and the final comment, rather than treating code review solely as end-to-end text generation.

\subsection{Code Review Automation}
To reduce the substantial manual effort involved in code review and improve its overall efficiency, extensive research has advanced the automation of various code review activities~\cite{rong2022modeling, li2022automating, lu2023llama, chouchen2024multicr, yang2024preliminary, hajari2024factoring, yu2024fine,tang2024codeagent, haider2024prompting, tufano2025automating, li2026issue}. These efforts span multiple tasks, including code change classification~\cite{chouchen2024multicr, yang2024preliminary}, reviewer recommendation~\cite{rong2022modeling, hajari2024factoring}, and review comment generation~\cite{li2022automating, lu2023llama, yu2024fine, haider2024prompting}. In this work, we focus specifically on review comment generation, which aims to alleviate reviewer burden by automatically suggesting actionable feedback for submitted code changes.

Existing approaches for automated review comment generation can be broadly categorized into information retrieval–based approaches~\cite{yang2022commentfinder}, PLM-based models~\cite{li2022automating, li2022auger, ben2024improving}, and LLM-based approaches~\cite{nashaat2024towards, tang2024codeagent, yu2024fine}.
Retrieval-based techniques, such as CommentFinder~\cite{yang2022commentfinder}, recommend review comments by identifying historically similar code changes. PLM-based approaches include CodeReviewer~\cite{li2022automating}, which introduces multiple review-oriented pre-training objectives over code diffs, and AUGER~\cite{li2022auger}, which applies deep learning models to support review activities.
DISCOREV~\cite{ben2024improving} further employs cross-task knowledge distillation to jointly model multiple review tasks through a cascade of interdependent models.
With the emergence of LLMs, recent work has explored prompting strategies and fine-tuning adaptations for code review~\cite{lu2023llama, nashaat2024towards, yu2024fine, sun2025bitsai, zhang2025laura, liu2025securereviewer}.
LLaMA-Reviewer~\cite{lu2023llama} adapts the LLaMA model using PEFT, while CodeMentor~\cite{nashaat2024towards} and Carllm~\cite{yu2024fine}
introduce datasets to facilitate LLM training and evaluation.
CodeAgent~\cite{tang2024codeagent} introduces a multi-agent LLM framework that coordinates specialized agents to collaboratively perform diverse code review tasks.
\citet{jaoua2025combining} combine LLMs with static analyzers to incorporate static-analysis knowledge into review generation.
BitsAI-CR~\cite{sun2025bitsai} adopts a two-stage architecture to improve comment precision in an industrial scenario, and LAURA~\cite{zhang2025laura} integrates retrieval, context augmentation, and structured guidance for higher-quality reviews.
ELF~\cite{10.1145/3762183} improves code review comment generation by incorporating reviewer experience into model training.
Beyond general review quality, SecureReviewer~\cite{liu2025securereviewer} focuses on security-aware code review by combining security-oriented fine-tuning with retrieval-augmented generation.
Industrial studies have also demonstrated the deployment of LLM-assisted code review in large-scale development environments.
AutoCommenter employs a T5-based model to identify coding-practice violations and associate them with corresponding best-practice rules in code review at Google~\cite{vijayvergiya2024ai} whereas RovoDev Code Reviewer from Atlassian focuses on context-aware review comment generation and incorporates explicit quality checks for factual correctness and actionability~\cite{tantithamthavorn2026rovodev}.
In parallel with advances in model design, recent studies have increasingly focused on code review data quality and more comprehensive evaluation benchmarks, including LLM-assisted curation of existing code review datasets ~\cite{sghaier2025harnessing}, fine-grained assessment of LLMs' code review comprehension~\cite{lin2025codereviewqa}, and repository-level end-to-end evaluation with rich development context~\cite{guo2025codefuse}.

More recently, optimization beyond supervised fine-tuning has been explored for review comment generation.
CRScore++~\cite{kapadnis2025crscore++} combines tool-augmented supervised fine-tuning with preference optimization, whereas CoRAL~\cite{sghaier2025leveraging} applies RL with rewards derived from semantic similarity and downstream code refinement.
However, these approaches largely retain a direct code-to-comment formulation, leaving key review decisions such as problematic-code localization and review-rule categorization implicit.
In contrast, our work formulates review comment generation as a structured review process that explicitly captures code localization and review-rule categorization, and incorporates these signals into both supervision construction and RL objectives.
This formulation enables direct optimization of verifiable intermediate decisions together with the quality of the final review comment.

\section{Methodology}
\label{methodology}

\begin{figure}
    \centering
    \includegraphics[width=\linewidth]{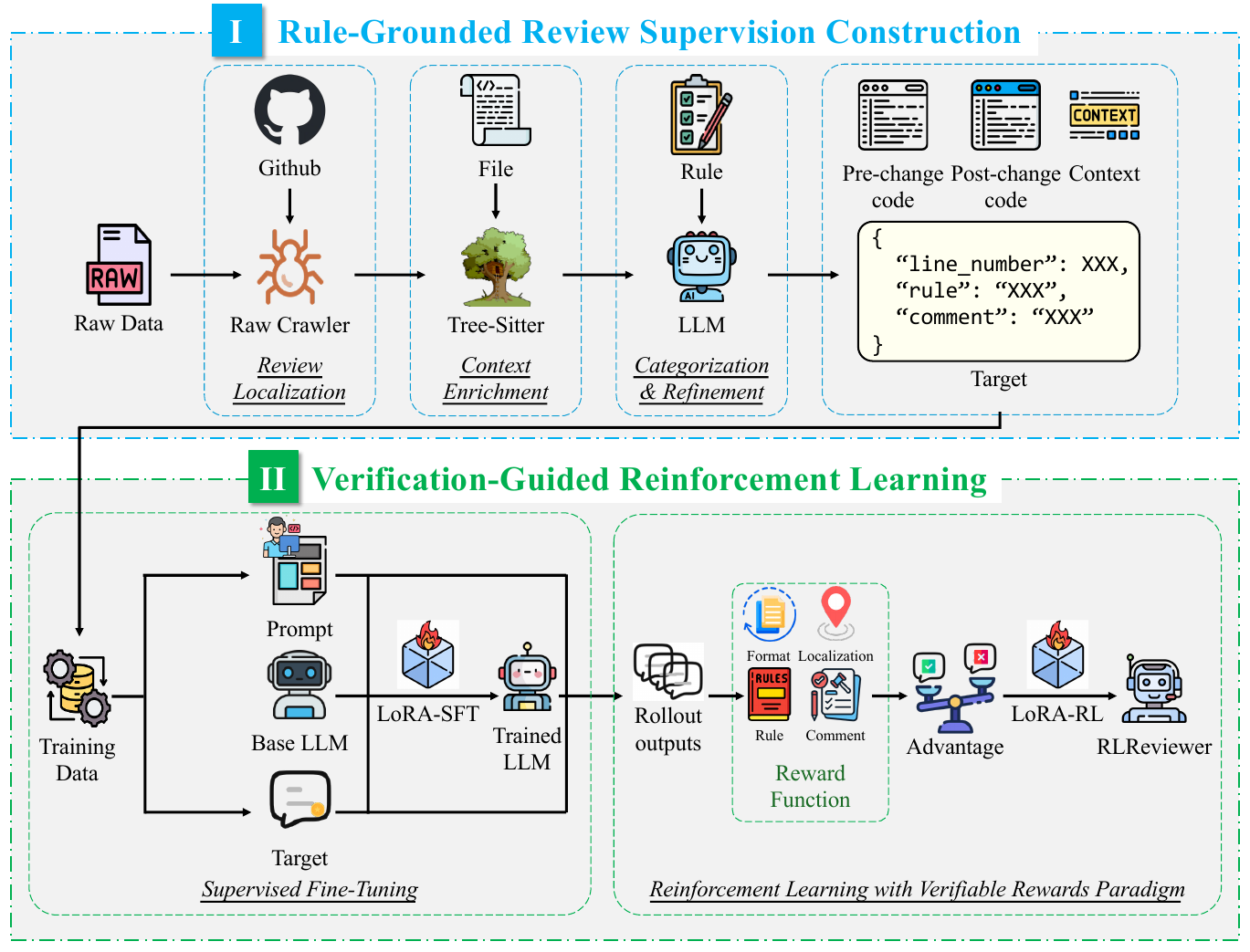}
    \caption{The overview of \TECH{}}
    \label{fig:overview}
\end{figure}
We present \TECH{}, an RL-based framework for automated code review comment generation that combines structured data construction with a dual-stage training strategy.
As shown in Figure~\ref{fig:overview}, \TECH{} first builds a high-quality dataset through three steps: review localization, context enrichment, and rule-based categorization and refinement.
Based on this dataset, \TECH{} trains the LLM in two stages, with SFT for domain adaptation followed by RL with a verifiable reward signal. The RL stage explicitly optimizes code localization and rule categorization, enabling more structured and accurate review comment generation.

\subsection{Rule-Grounded Review Supervision Construction}
\label{sec:data_construction}

Prior studies~\cite{li2022automating, lu2023llama, yu2024fine} mainly treat automated code review as a one-pass generation task, directly producing comments from diff patches.
\TECH{} instead operationalizes code review as a structured, multi-stage process.
It explicitly decomposes review generation into localization, rule categorization, and comment formulation, enabling each step to be modeled and optimized independently.
Concretely, \TECH{} (1) constructs a high-quality comment generation dataset with precise, fine-grained localization signals; (2) augments diff-based representations with structural program context to support robust semantic understanding; and (3) normalizes review comments by grounding them in explicit rule categories with refined, rule-consistent explanations.

\smallskip
\noindent
\textbf{Review Localization.}
Existing benchmarks for review comment generation, like CodeReviewer~\cite{li2022automating}, typically do not provide explicit information about review locations.
Therefore, following prior work~\cite{guo2025intention}, \TECH{} constructs a comment generation dataset with accurate review localization using the GitHub REST API.\footnote{\url{https://docs.github.com/en/rest/pulls/comments?apiVersion=2022-11-28\#get-a-review-comment-for-a-pull-request}}
This API allows \TECH{} to retrieve all review comments associated with a given pull request, together with a partial diff hunk (referred to as the $diff\_hunk$ field in the API’s JSON response\footnote{\url{https://api.github.com/repos/zephyrproject-rtos/zephyr/pulls/comments/654303708}}) and the corresponding file path.
The partial diff hunk often contains only the code preceding the reviewed line, while the code following the comment is omitted.
To address the missing diff context, \TECH{} further crawls the complete file-level diffs from the corresponding pull request and aligns them with the reviewed line.
Given a pull request consisting of commits $(\mathit{commit}_1, \mathit{commit}_2, \ldots, \mathit{commit}_n)$, a reviewer may inspect the cumulative changes from $\mathit{commit}_m$ to $\mathit{commit}_n$ ($m \leq n$) and provide comments based on the aggregated diffs.
To recover the complete diff context, \TECH{} traverses the preceding commits in reverse order and computes diffs relative to $\mathit{commit}_n$.
It then extracts the full diff content corresponding to the file that contains the partial diff hunk, based on the file path.
Using regular expressions, \TECH{} parses this file-level diff into individual diff hunks and identifies the full diff hunk that best matches the partial one.
Through this procedure, \TECH{} reconstructs the complete diff hunk actually reviewed by the developer, thereby providing a more realistic and accurate localization of review comments.

\smallskip
\noindent
\textbf{Context Enrichment.}
Diff-based representations provide only a localized view of code changes and often omit critical semantic information, such as surrounding definitions, control-flow structure, and implicit function-level assumptions.
Relying solely on such partial context may yield underspecified or misleading review comments, particularly when the correctness or quality of a change depends on interactions beyond the modified lines.
To mitigate this limitation, \TECH{} enriches the diff with structurally meaningful contextual information derived from static analysis.
Specifically, \TECH{} employs Tree-sitter~\cite{brunsfeld2024tree} to parse source files and extract all function definitions along with their corresponding start and end line numbers.
Given a reviewed line, \TECH{} identifies the enclosing function and treats it as the semantic scope of the review.
Within this scope, \TECH{} includes the function signature (i.e., the function name, return type, and parameters) together with the function body, thereby making explicit the functional boundary and interface in which the change operates.
Function-level context provides a semantically coherent representation that implicitly captures control-flow structure, data dependencies, and local execution constraints.
By anchoring review reasoning at this level, \TECH{} moves beyond fragmented line-level edits and enables reasoning about behavioral correctness and code quality within a well-defined semantic unit.

Beyond mere localization, establishing a precise alignment between the reviewed code and its change semantics is critical for constructing effective supervision signals and optimizing downstream rewards.
To this end, \TECH{} decomposes each diff hunk into pre-change and post-change code segments, explicitly representing which statements existed before the change, which were removed, and which were newly introduced.
The pre-change code contains unchanged and deleted statements, while the post-change code consists of unchanged and added statements.
Each statement is further annotated with its original line number and change status (i.e., ``-'' for deleted statements and ``+'' for added statements).
This structural decomposition ensures that the model can distinguish the specific context of the review comments, thereby facilitating accurate supervision and reward computation based on the statement-level dynamics.

\begin{figure}
    \centering
    \includegraphics[width=\linewidth]{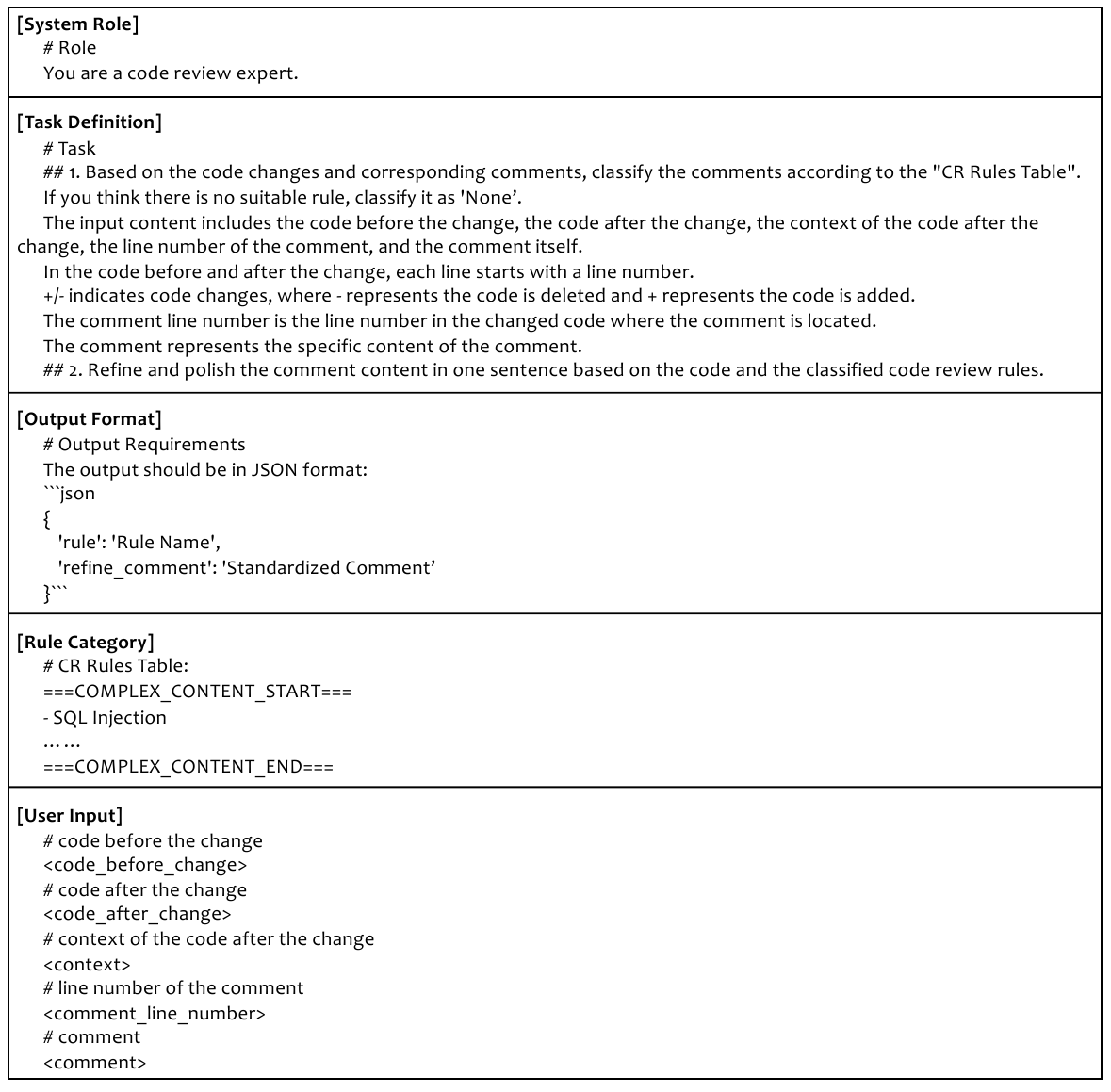}
    \caption{The prompt for classifying and refining review comments}
    \label{fig:category_prompt}
\end{figure}

\smallskip
\noindent
\textbf{Rule Categorization and Comment Refinement.}
Original review comments are often overly colloquial and lack formal rigor, which can negatively affect their clarity and overall quality.
To address this issue, after collecting both the diff patch and function-level contextual information, \TECH{} employs an LLM to explicitly classify each review comment according to its underlying rule category.
Based on the assigned rule category, \TECH{} further refines the comments using the LLM, ensuring that the revised feedback adheres to appropriate review principles and exhibits improved precision and formality.
To enable this rule-aware refinement process, \TECH{} adopts a comprehensive taxonomy of code review rules derived from
BitsAI-CR~\cite{sun2025bitsai}, as its rule-level organization aligns well with our refinement task and is grounded in large-scale industrial code-review practice.
Its taxonomy organizes review knowledge into concrete rules for automated issue detection and review generation, while capturing language-specific characteristics such as idiomatic patterns, performance considerations, and common pitfalls across diverse programming ecosystems.
Following this taxonomy, the rule categories are organized into four high-level dimensions:

\begin{itemize}
    \item \textbf{Security Vulnerability}: This dimension comprises eight categories and focuses on security-related issues that can compromise system integrity, confidentiality, or availability, e.g., SQL Injection, Improper Password Handling, and Cross-Site Scripting (XSS).
    \item \textbf{Code Defect}: This dimension comprises thirteen categories and focuses on correctness-related issues due to error handling, logic flaws, and resource management that may cause functional failures, e.g., Loop Logic Errors, Null Pointer Exception, and Syntax Issue.
    \item \textbf{Maintainability and Readability}: This dimension comprises fourteen categories and targets issues resulting from code clarity, consistency, and structure that hinder code comprehension and long-term maintenance, e.g., Unclear Naming, Code Duplication, Magic Numbers/Strings, Variable Naming Conventions, and Spelling Error.
    \item \textbf{Performance Issue}: This dimension comprises six categories and concerns inefficiencies that degrade runtime performance, e.g., Unoptimized Loops, Inappropriate Data Structures, and Excessive I/O Operations.
\end{itemize}

\begin{figure}[htb]
    \centering
    \includegraphics[width=\linewidth]{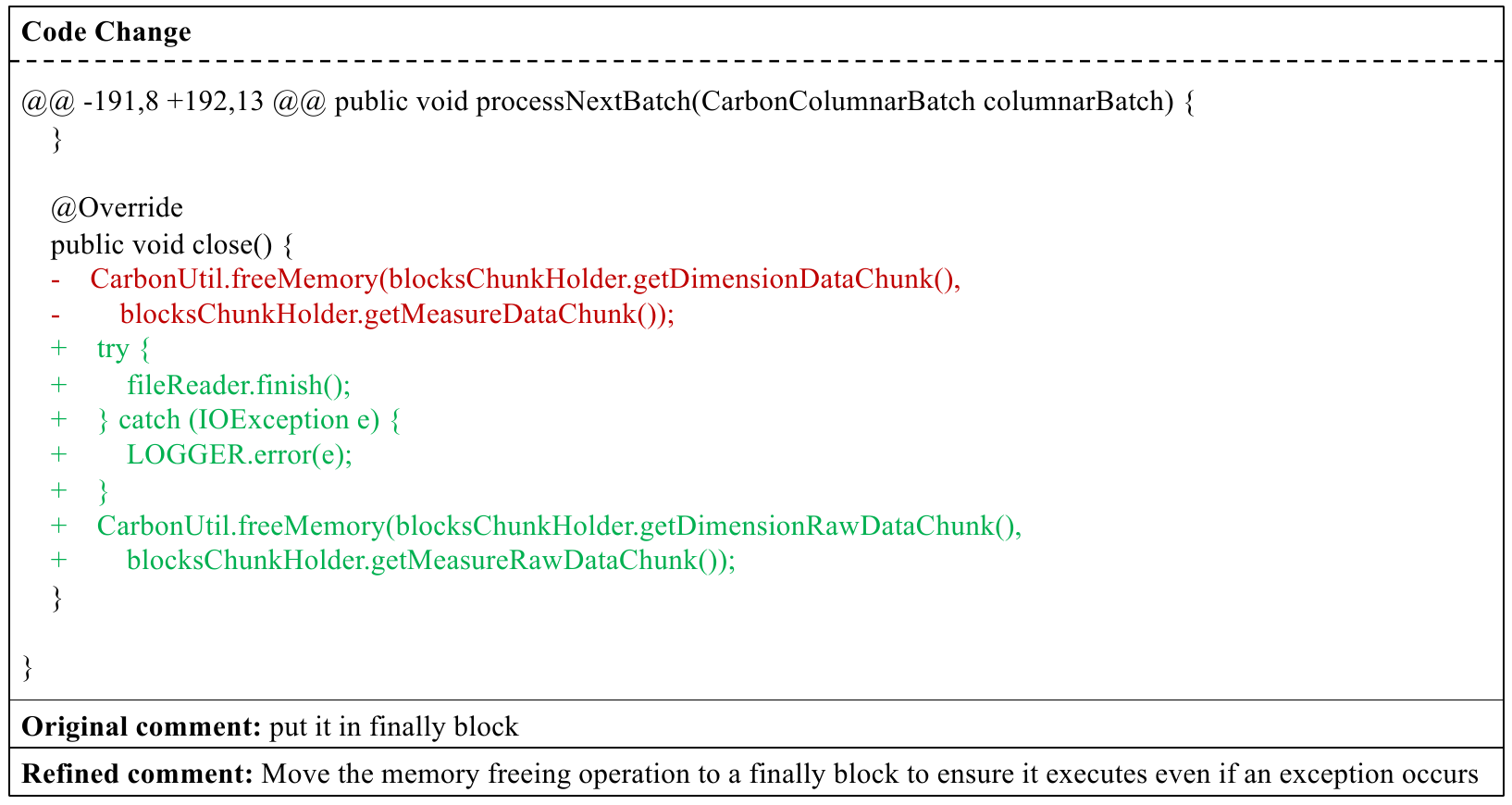}
    \caption{An example of the refined comment}
    \label{fig:comment_refine}
\end{figure}

As illustrated in Figure~\ref{fig:category_prompt}, \TECH{} provides a prompt design for rule category classification and comment refinement.
In the system prompt, \TECH{} explicitly defines the role of the LLM and details the workflow, which instructs the LLM to classify a comment into an appropriate rule category and refine it accordingly.
The output is strictly constrained to a predefined structured representation.
Finally, \TECH{} lists all rule categories as references to guide the LLM.
In the user prompt, \TECH{} provides the pre-change and post-change code segments, the surrounding contextual information, and the original comment.
Upon processing these inputs, the LLM generates a response containing the identified rule category.
Subsequently, data instances where the predicted rule category falls outside the predefined rule taxonomy are discarded.
This process produces a curated, high-quality code review dataset with a structured format that includes the comment location, the corresponding rule category, and the refined review comment.
To further illustrate how \TECH{} refines review comments during this process, Fig.~\ref{fig:comment_refine} compares an original reviewer comment with its LLM-refined counterpart.
The code change modifies the resource-cleanup logic in the \texttt{close()} method, with deleted and added lines highlighted in red and green, respectively.
The original comment, ``put it in finally block,'' identifies the required modification but leaves its rationale implicit.
In contrast, the refined comment explicitly states that memory cleanup should be moved to the \texttt{finally} block to ensure cleanup even when an exception occurs.
This example demonstrates how comment refinement can recover implicit rationale from contextualized review feedback, making the supervision signal more explicit without altering the reviewer's underlying intent.

\subsection{Verification-Guided Reinforcement Learning}
Building upon the constructed rule-grounded review supervision, \TECH{} trains the LLM with a dual-stage pipeline: Supervised Fine-Tuning followed by Reinforcement Learning with Verifiable Rewards (RLVR).
While recent work suggests that RL alone can elicit strong reasoning behaviors~\cite{guo2025deepseek}, purely RL-based training without explicit supervised guidance often leads to unstable and low-quality generations, including reduced readability, stylistic inconsistency, and mixed-language outputs.
Moreover, the well-known instability of RL in early training can further exacerbate these issues~\cite{mnih2015human, mnih2016asynchronous}.
To mitigate them, \TECH{} first performs SFT to establish a stable initialization that preserves linguistic quality and formatting consistency, thereby reducing the risk of early-stage optimization collapse~\cite{guo2025deepseek, wen2025vul}.
Starting from this initialization, RLVR then refines the LLM toward verifiable, task-specific objectives, enabling a controlled transition from imitation-based learning to reward-driven optimization.
\begin{figure}
    \centering
    \includegraphics[width=\linewidth]{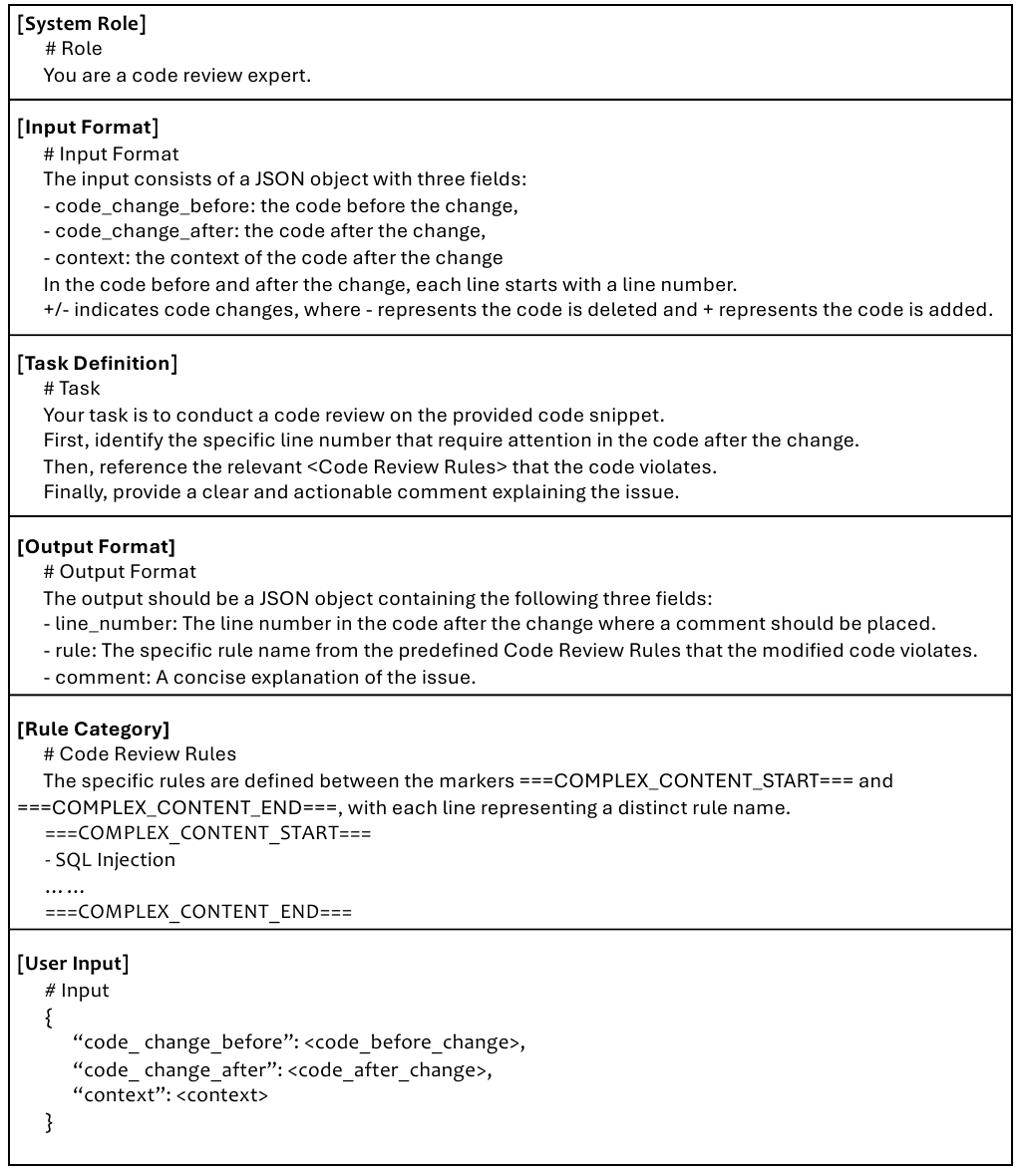}
    \caption{The prompt for LLM training and inference}
    \label{fig:training_prompt}
\end{figure}

\textbf{(I) Supervised Fine-Tuning.}
\TECH{} adapts the base LLM using a PEFT strategy based on LoRA~\cite{hu2022lora} to avoid the high computational cost and potential overfitting associated with full fine-tuning.
In this stage, the backbone model remains frozen while trainable low-rank updates are injected into selected weight matrices.
Specifically, for a weight matrix $W \in \mathbb{R}^{d \times k}$, the adapted parameterization is defined as:
\begin{equation}
    W' = W + \Delta W, \quad \text{with} \quad \Delta W = BA,
\end{equation}
where $A \in \mathbb{R}^{r \times k}$, $B \in \mathbb{R}^{d \times r}$, and the rank $r \ll \min(d, k)$.
During training, only the low-rank matrices $A$ and $B$ are updated, which substantially reduces the number of trainable parameters while preserving the pre-trained model's general capabilities.
The model is optimized on a labeled dataset $\mathcal{D} = \{(x_i, y_i)\}_{i=1}^{N}$, where $x_i$ denotes the input prompt and $y_i$ is the corresponding target output.
The training objective minimizes the negative log-likelihood:
\begin{equation}
    \mathcal{L}_{\mathrm{SFT}} = - \sum_{i=1}^{N} \log p_{\theta}(y_i \mid x_i).
\end{equation}
As shown in Figure~\ref{fig:training_prompt}, the prompt is composed of a system prompt and a user prompt.
The system prompt explicitly defines the model’s role, task specification, input–output schema, and review rule category, while the user prompt provides a structured representation of the code diff together with its enriched contextual information.
Conditioned on this composite prompt, the model is trained to generate a structured output that includes the reviewed line number, the corresponding violated rule, and an explanatory review comment.
Through instruction tuning, the model learns to consistently map code changes and contextual information to the target output schema defined by the curated dataset.

\textbf{(II) Reinforcement Learning with Verifiable Rewards Paradigm.}
Upon completion of the SFT phase, the model undergoes further refinement through the RLVR procedure.
While SFT establishes a baseline for linguistic fluency and structural compliance, RL extends beyond mere imitation of training examples by actively exploring the broader reasoning space.
By optimizing against task-specific, verifiable reward signals, the RL stage aims to guide the model toward generating analytically rigorous and logically correct evaluations, rather than merely producing superficially plausible text.
Specifically, by leveraging precise guidance in localization and rule alignment, RL enables the model to internalize the underlying principles of code-review guidelines.
Given this objective, the design of the reward function becomes critical.
Reward functions play a central role in RLVR, as they define the optimization landscape of the policy.
In this work, \TECH{} designs a rule-based verifiable reward function that explicitly constrains both the output format and the reward computation process, aiming to mitigate reward hacking.
\TECH{} first introduces a format verification signal to ensure that model outputs conform to a predefined structured representation.
Rather than treating formatting as an implementation detail, \TECH{} explicitly models it as a prerequisite for downstream reward computation.
This design reflects realistic deployment scenarios, where malformed outputs cannot be reliably parsed or evaluated.
Specifically, the format verification signal defines a format score, denoted as $S_{\text{format}}$ (Equation~\ref{eq:format}), which strictly requires the output to follow a JSON format containing three keys: \texttt{``line\_number''}, \texttt{``rule''}, and \texttt{``comment''}.
Only outputs that satisfy all format constraints are considered format-compliant and eligible for further evaluation.

\begin{equation}
\label{eq:format}
\small
S_{\text{format}} =
\begin{cases}
0, & \text{otherwise},\\
1, & \text{format correct}.
\end{cases}
\end{equation}

The second reward component evaluates whether the model correctly identifies the problematic code location and the corresponding review rule, which together constitute the core diagnostic capability of a code review system.
Drawing on existing work on verifiable and rule-based reward design~\cite{zhang2025r1vllearningreasonmultimodal, sim2025lessonstraininggroundedllms}, \TECH{} formulates this component using explicit correctness checks for the two diagnostic predictions.
Prior generation-oriented studies~\cite{dou2024stepcoder,lu2025learning,wang2025rlcoder} further motivate the use of differentiated supervision signals that capture task-relevant differences in output quality.
Accordingly, \TECH{} adopts a non-additive location--rule scoring scheme to distinguish partial correctness from complete diagnostic alignment.
Specifically, as defined in Equation~\ref{eq:location_rule}, the location-and-rule consistency score $S_{\text{location\&rule}}$ assigns a score of 3 when both the location and rule are correctly predicted, a score of 1 when only one of them matches, and 0 otherwise.
\begin{equation}
\label{eq:location_rule}
\small
S_{\text{location\&rule}} =
\begin{cases}
0, & \text{if neither the location nor the rule matches},\\
1, & \text{if exactly one of the location or the rule matches},\\
3, & \text{if both the location and the rule match}.
\end{cases}
\end{equation}
The $0$--$1$--$3$ values preserve partial credit for a single correct prediction while placing an additional margin on joint correctness; taking a single correct prediction as unit credit, 3 is the smallest integer exceeding the additive score of 2.
This non-uniform score gap provides a stronger optimization signal, encouraging the model to achieve joint diagnostic correctness rather than superficial or partial alignment.

To assess the quality of the generated comment, \TECH{} further incorporates a comment quality score $S_{\text{comment}}$ as the third reward component, which combines BLEU~\cite{papineni2002bleu, li2022automating, lu2023llama} and SentenceBERT~\cite{reimers2019sentence,haque2022semantic, sun2023prompt}, as shown in Equation~\ref{eq:comment}.
This design is motivated by the limitations of existing single-metric supervision.
Token-level metrics such as BLEU primarily measure surface-form overlap and may penalize semantically correct comments that differ lexically from references, while embedding-based semantic metrics alone are less sensitive to syntactic correctness and phrasing quality.
Optimizing with either metric in isolation, therefore, provides incomplete guidance for comment generation.
By jointly integrating BLEU and SentenceBERT, \TECH{} provides complementary supervision at both the syntactic and semantic levels.
BLEU encourages well-formed phrasing, whereas SentenceBERT captures sentence-level semantic equivalence.
We choose this pair because both have been widely adopted in prior studies~\cite{li2022automating, lu2023llama,haque2022semantic, sun2023prompt} and provide complementary syntactic and semantic signals that jointly offer more complete guidance for RL.

\begin{equation}
\label{eq:comment}
\small
\begin{aligned}
S_{\text{comment}}
&= 0.5 \cdot \text{BLEU}(\text{predict},\, \text{ground-truth}) \\
&\quad + 0.5 \cdot \text{SentenceBERT}(\text{predict},\, \text{ground-truth})
\end{aligned}
\end{equation}
Finally, the overall reward is computed as a format-gated weighted combination of $S_{\text{format}}$, $S_{\text{location\&rule}}$, and $S_{\text{comment}}$, as defined in Equation~\ref{eq:reward}, where $o$ denotes the rollout output of the LLM during training.
\begin{equation}
\label{eq:reward}
\small
\begin{aligned}
\text{Reward}(o)
&= S_{\text{format}} \cdot \Big(
      W_{\text{format}}
      + W_{\text{location\&rule}} \cdot S_{\text{location\&rule}}
      + W_{\text{comment}} \cdot S_{\text{comment}}
    \Big)
\end{aligned}
\end{equation}

The reward weights are designed to reflect the intended hierarchy among the optimization objectives rather than an empirically tuned weighting scheme.
Format validity acts as a hard gate: only outputs satisfying the required format receive the subsequent diagnostic and comment-quality rewards.
For a valid output, format compliance, location--rule correctness, and comment quality contribute at most 10\%, 30\%, and 60\% of the total reward, respectively.
This allocation prioritizes the quality of the user-facing review comment while retaining explicit supervision for structural validity and intermediate review decisions.
Since the location--rule score ranges up to $3$, setting $W_{\text{location\&rule}}=0.1$ bounds its maximum contribution to $0.3$.
Together with $W_{\text{format}}=0.1$ and $W_{\text{comment}}=0.6$, the overall reward is therefore normalized to a maximum of $1.0$.

By integrating these verifiable rule-based components, the reward function $r(\mathbf{x}, \mathbf{y}_i)$ establishes a hierarchical feedback mechanism.
This design provides a dense and objective reinforcement signal that mitigates reward sparsity and progressively guides the policy to satisfy structural constraints, achieve logical correctness, and maintain semantic alignment with the target.
Since the reward function is defined over complete sequences rather than individual tokens, \TECH{} adopts GSPO~\cite{zheng2025group} as the underlying RL algorithm.
GSPO is a recently proposed policy optimization framework that extends clipped policy-gradient approaches (e.g., PPO~\cite{schulman2017proximal}) to long-horizon sequence generation by normalizing importance ratios at the sequence level rather than the token level~\cite{zheng2023click}. This design makes GSPO particularly suited for tasks in which rewards are naturally defined and evaluated over complete output sequences, and it has demonstrated strong empirical performance in such settings.
Review comment generation is inherently a sequence-level task: review quality depends on global properties such as accurate code localization, correct rule categorization, and overall semantic coherence.
These properties cannot be reliably decomposed into independent token-level rewards.
GSPO therefore aligns naturally with the verification-guided reward design of \TECH{}, enabling stable optimization over sequence-level, verifiable objectives while avoiding the high variance typically introduced by token-level importance sampling.
Specifically, the objective function for sequence generation is defined as follows:
\begin{equation}
\label{eq:gspo}
\small
\begin{aligned}
\mathcal{J}_{\mathrm{GSPO}}(\theta)
=
\mathbb{E}_{x \sim \mathcal{D},\, \{y_i\}_{i=1}^{G} \sim \pi_{\theta_{\mathrm{old}}}(\cdot \mid x)}
\left[
\frac{1}{G}
\sum_{i=1}^{G}
\min\!\Big(
s_i(\theta)\,\hat{A}_i,\;
\mathrm{clip}\!\left(s_i(\theta),\, 1-\epsilon,\, 1+\epsilon\right)\hat{A}_i
\Big)
\right]
\end{aligned}
\end{equation}
where $\mathcal{D}$ denotes the distribution of code-review queries used during the training, and $\mathbf{x}$ represents a sampled query.
The old and current policies are denoted by $\pi_{\theta_{\text{old}}}$ and $\pi_{\theta}$, respectively, and $\mathbf{y}_i$ refers to a rollout output (i.e., a complete response) sampled from the corresponding policy.
The parameter $G$ is the number of sequences sampled for each query in an iteration, and $\epsilon$ is the clipping threshold.
$s_i(\theta)$ denotes the sequence-level importance ratio based on sequence likelihood~\cite{zheng2023click, zheng2025group}:
\begin{equation}
\label{eq:si}
\small
\begin{aligned}
s_i(\theta)
&= \left(
\frac{\pi_{\theta}(\mathbf{y}_i|\mathbf{x})}{
\pi_{\theta_{\text{old}}}(\mathbf{y}_i|\mathbf{x})}
\right)^{\frac{1}{|\mathbf{y}_i|}} \\
&= \exp \left(
\frac{1}{|\mathbf{y}_i|}
\sum_{t=1}^{|\mathbf{y}_i|}
\log
\frac{\pi_{\theta}(y_{i,t}|\mathbf{x}, \mathbf{y}_{i,<t})}{
\pi_{\theta_{\text{old}}}(y_{i,t}|\mathbf{x}, \mathbf{y}_{i,<t})}
\right)
\end{aligned}
\end{equation}

The advantage function $\hat{A}_{i}$ is computed at the sequence level and assigned uniformly across tokens within the same sequence:
\begin{equation}
\label{eq:ait}
\small
\hat{A}_{i}
=
\frac{
r(\mathbf{x}, \mathbf{y}_i)
-
\operatorname{mean}\left(\{ r(\mathbf{x}, \mathbf{y}_i) \}_{i=1}^G \right)
}{
\operatorname{std}\left(\{ r(\mathbf{x}, \mathbf{y}_i) \}_{i=1}^G \right)
}
\end{equation}
where $r$ is the reward function defined in Equation~\ref{eq:reward}.
Consistent with the SFT stage, \TECH{} continues to employ LoRA for PEFT during RL training.
This ensures that the benefits of reduced computational cost and mitigated overfitting are maintained throughout the entire training pipeline.
This stable and efficient fine-tuning setup enables the RL process to effectively optimize the policy towards the reward objectives.
Consequently, the RL training phase equips the model to produce outputs that not only maintain syntactic consistency with the SFT baseline but also achieve measurable improvements in factual accuracy, logical soundness, and functional completeness.
Since both stages employ an identical prompt template, the substantial performance improvements observed during the RL stage can be directly attributed to the model's enhanced capacity for self-correction and goal-directed reasoning, developed to optimize the mapping between code locations and their corresponding rule categories under the influence of reward signals.
Overall, the RLVR paradigm enables \TECH{} to transform code review generation from pattern imitation to verifiable reasoning.
By optimizing against structured, rule-based rewards, the model learns to ground its comments in precise code locations and explicit review rules, addressing key limitations of purely SFT-based approaches.

\section{Experimental Setup}
\label{setup}
In this section, we introduce our experimental setup, including the research questions addressed, the studied datasets, the baselines, the evaluation metrics, and the implementation details.

\subsection{Research Questions}

To evaluate the effectiveness of \TECH{} for automated review comment generation, we conduct a series of experiments to address the following three research questions.

\begin{itemize}
    \item \textbf{RQ1:} How does \TECH{} perform compared with existing state-of-the-art approaches?
    \item \textbf{RQ2:} What effect do verification-guided RL and reward function designs have on the performance of \TECH{}?
    \item \textbf{RQ3:} How does \TECH{} perform in human and LLM-assisted evaluation?
\end{itemize}

\subsection{Studied Dataset}
To evaluate \TECH{}, we adopt the CodeReviewer dataset~\cite{li2022automating}, a widely used benchmark for automated code review~\cite{lu2023llama, ben2024improving}. Although the comment generation subset does not explicitly annotate review locations, its code refinement subset links each instance to the original repository, allowing the required location information to be recovered. Following existing work~\cite{sghaier2025harnessing}, we therefore base our evaluation on this subset.
Consistent with prior studies~\cite{tufano2022using}, we partition the dataset into training, validation, and test splits using an 8:1:1 ratio, resulting in 115,114, 14,246, and 14,721 instances, respectively.
In addition, the CodeReviewer dataset construction retains only the earliest comment when multiple comments are associated with the same diff hunk, which helps prevent information leakage across splits.
Consequently, the same code change does not appear in both the training and test sets in our dataset.

\textbf{Test set construction}. The original test set does not provide annotations for review localization or code review rule categories, making fine-grained evaluation infeasible.
To address this limitation, we adopt the rule-grounded review supervision construction introduced in \TECH{} to curate a high-quality, structured evaluation dataset. Each instance is annotated with the review location, the corresponding rule category, and a refined review comment, which together serve as the ground truth.
To ensure the reliability of these annotations and their associated function-level contexts, we conduct a human-verification sanity check. Specifically, we randomly sample 384 instances from the test split using stratified sampling across the four review dimensions, corresponding to a 95\% confidence level with a 5\% margin of error. One author manually verifies the correctness of the function context, rule category, and refined comment. To assess inter-annotator agreement, a second author independently reviews a stratified subset of 100 instances from the same sample.
The verification indicates that, for 91.41\% of the sampled instances, all three aspects are correct: the target code is accurately localized, the issue is correctly categorized, and the review comment is well refined.
Cohen’s kappa coefficient~\cite{mchugh2012interrater} on the 100-instance subset is 0.76, indicating substantial agreement beyond chance.
Overall, these results suggest that our combined Tree-sitter and LLM-based processing pipeline produces reliable test-set annotations, consistent with prior findings that LLM-assisted judgments can closely align with human assessments~\cite{zheng2023judging,li2023alpacaeval,sghaier2025harnessing}.

\subsection{Baselines}

To provide a comprehensive and fair evaluation, we categorize the studied baselines into two groups: prompting-based approaches (vanilla LLMs) and customized approaches, which include both PLM- and LLM-based approaches. This categorization reflects different levels of model adaptation and allows us to assess performance from general-purpose prompting to task-specific customization.

\textbf{(a) Prompting-based Approaches (vanilla LLMs).} For prompting-based approaches, we focus on widely adopted, high-performing open-source LLMs and explicitly consider model scale variation to examine how performance evolves with increasing model capacity.
Following prior studies~\cite{haider2024prompting, liu2025securereviewer}, we select three representative LLM families that have been used in recent code review research: \textbf{Llama-3.1} (8B and 70B), \textbf{Qwen2.5-Coder} (7B, 14B, and 32B), and \textbf{DeepSeek-Coder} (6.7B and 33B). For all models, we use their corresponding Instruct variants to ensure fair comparison under instruction-following settings.
In addition, we include \textbf{Claude Sonnet 5.5}~\cite{anthropic2026claudesonnet55} to evaluate how a frontier off-the-shelf commercial LLM performs under our structured three-subgoal formulation without task-specific training.

\textbf{(b) Customized Approaches.} For customized approaches, we include four commonly cited or recent SFT-based models: \textbf{CodeReviewer}~\cite{li2022automating}, \textbf{LLaMA-Reviewer}~\cite{lu2023llama}, \textbf{DISCOREV}~\cite{ben2024improving}, and \textbf{CuREV}~\cite{sghaier2025harnessing}. CodeReviewer is a pre-trained encoder–decoder model tailored for code review, incorporating multiple domain-specific pre-training objectives over code diffs and review comments. LLaMA-Reviewer adapts a general-purpose LLM to the code review task using PEFT, achieving competitive performance with a small fraction of trainable parameters.
DISCOREV applies cross-task knowledge distillation between review comment generation and downstream code refinement.
CuREV enhances review comment generation by leveraging LLM-curated review data for fine-tuning.
We also include \textbf{CodeAgent}~\cite{tang2024codeagent}, a multi-agent code review framework based on inter-agent communication and debate for automated code review.
In addition, we include a recent competitive prompting-based customized approach, namely \textbf{LAURA}~\cite{zhang2025laura}, which integrates review exemplar retrieval, context augmentation, and systematic guidance to enhance code review performance.

Several other related approaches are not included as direct baselines due to differences in task formulation, training dependencies, or artifact availability.
Specifically, CoRAL~\cite{sghaier2025leveraging} primarily relies on an auxiliary LLM fine-tuned for downstream code refinement as a reward model, introducing an external training dependency beyond our standalone setting.
Carllm~\cite{yu2024fine} is not included because it formulates code review as issue-existence prediction rather than review comment generation.
CRScore++~\cite{kapadnis2025crscore++} is excluded because the publicly available artifacts and implementation details are insufficient to support faithful reproduction and evaluation.

\subsection{Evaluation Metrics}
Given that the overall task consists of two explicit reasoning steps (localizing the code line requiring review and classifying the associated rule category), both of which can be formulated as multi-class classification problems, we adopt \textbf{accuracy}~\cite{xie2024fastlog, xu2024unilog, shu2025an} as the primary evaluation metric for these two subtasks.

\begin{itemize}
    \item \textbf{Location Accuracy}: This metric evaluates the model’s ability to correctly identify the code line that requires review.
    A prediction is considered correct if the predicted line number exactly matches the ground-truth line number.
    Formally, location accuracy is defined as:
    $$Location = \frac{\text{Correctly Predicted Lines}}{\text{Total Instances}}$$

    \item \textbf{Rule Accuracy}: This metric measures the model’s performance in assigning the correct review rule category.
    A prediction is considered correct if the predicted category exactly matches the corresponding ground-truth category.
    Rule accuracy is computed as:
    $$Rule = \frac{\text{Correctly Predicted Categories}}{\text{Total Instances}}$$
\end{itemize}

To assess the quality of the generated review comments, we further employ \textbf{BLEU} and \textbf{SentenceBERT}, following established practices in prior work~\cite{papineni2002bleu, li2022automating, lu2023llama, reimers2019sentence, sun2023prompt, haque2022semantic, zhao2026sere}.

\begin{itemize}
    \item \textbf{BLEU}: We specifically utilize the BLEU-4 score, which quantifies the $n$-gram overlap between the generated and reference comments for $n$ ranging from 1 to 4.
    A higher score indicates better token-level agreement.

    \item \textbf{SentenceBERT}: SentenceBERT measures semantic similarity by first encoding the two review comments into embeddings within a unified vector space and then computing their cosine similarity to quantify their semantic closeness.
    A higher SentenceBERT score indicates greater semantic and contextual alignment between the two texts.
\end{itemize}

\subsection{Implementation Details}
\label{4_implementation}
For the rule categorization and comment refinement tasks, we use DeepSeek-V3 via the official API~\cite{deepseek_api_docs}.
Considering the cost constraints, we select Qwen2.5-Coder-7B-Instruct as the base model of \TECH{}, which has demonstrated strong capabilities in code-related tasks~\cite{wen2025vul, liu2025securereviewer}.
The embedding model for the SentenceBERT metric is all-MiniLM-L6-v2~\cite{allMiniLML6v2_hf}.

Inspired by prior studies~\cite{lu2023llama,yu2024fine,wen2025vul}, we adopt the LoRA technique during the SFT stage, with the rank set to 16, the scaling factor $\alpha$ set to 32, and a dropout rate of 0.05.
To improve memory efficiency and computational throughput, we further apply 4-bit quantization.
For training, the per-device batch size is set to 4, together with a gradient accumulation step of 8, yielding an effective batch size of 256.
We train the model for 3 epochs using a learning rate of $1\times10^{-5}$.
A cosine decay learning rate scheduler with a warmup ratio of 0.1 is employed.
The maximum input sequence length is fixed at 8,192 tokens.
These configurations follow commonly adopted configurations in prior LLM fine-tuning studies.
For the RL stage, we similarly employ LoRA with a rank of 16 and an $\alpha$ value of 32.
The model is trained for 3 epochs with a learning rate of $1\times10^{-5}$ and a warmup ratio of 0.05.
The per-device mini-batch size is set to 8, resulting in an effective mini-batch size of 64, while the overall training batch size is fixed at 256.
Regarding sequence and rollout settings, the maximum input and output lengths are set to 8,192 and 1,024 tokens, respectively.
We generate 8 rollouts per input and apply clipping with a lower ratio of $3\times10^{-4}$ and an upper ratio of $4\times10^{-4}$.
A linear warmup schedule with a warmup ratio of 0.05 is used during RL training, and the rollout temperature is set to 1.0.

For the CodeReviewer and DISCOREV baselines, we use their publicly released reproduction packages with default settings.
For CuREV, we apply its data cleaning process while retaining our original refined comments.
To ensure a fair and up-to-date comparison, we update LLaMA-Reviewer by replacing its original backbone with Qwen2.5-Coder-7B-Instruct, which is also used by \TECH{}, and apply identical fine-tuning configurations.
For LAURA, we use its official reproduction package with the default parameter settings and the DeepSeek-V3 backbone.
Since LAURA relies on pull request–level context that is unavailable in our setting, we provide only function-level context for consistency. Moreover, when LAURA generates multiple review comments, we evaluate only the first output.
As CodeAgent is originally designed for commit-level review, we adapt it to our function-level evaluation setting to ensure a fair comparison.
For Claude Sonnet 5.5, we invoke the model through its official API with default settings, using the same structured prompt template as \TECH{}.
For all remaining open-source baselines, we download the corresponding open-source models from HuggingFace~\cite{huggingface} and set the inference temperature to 0, following prior work~\cite{ahmed2024automatic}.
All experiments are conducted on an Ubuntu machine equipped with eight NVIDIA A800-SXM4-80GB GPUs.

\section{Results}
\label{results}
In this section, we present our three research questions (RQ1–RQ3) along with their corresponding analysis processes and results.

\subsection{RQ1: How does \TECH{} perform compared with existing state-of-the-art approaches?}
\label{sec:rq1}

\begin{table*}[t]
  \centering
  \caption{Experimental results of \TECH{} and baselines on the CodeReviewer dataset}
  \label{tab:rq1}
  \resizebox{.8\textwidth}{!}{
    \begin{tabular}{ccccc}
    \toprule
    \textbf{Approach} & \textbf{Location} & \textbf{Rule} & \textbf{BLEU} & \textbf{SentenceBERT} \\
    \midrule
    Llama-3.1-8B-Instruct & 23.06\% & 3.81\% & 4.83  & 17.56 \\
    Llama-3.1-70B-Instruct & 38.20\% & 14.52\% & 8.68  & 31.02 \\
    Qwen2.5-Coder-7B-Instruct & 37.23\% & 11.34\% & 9.59  & 36.90 \\
    Qwen2.5-Coder-14B-Instruct & 42.00\% & 13.67\% & 9.87  & 37.70 \\
    Qwen2.5-Coder-32B-Instruct & 36.92\% & 13.31\% & 8.21  & 31.64 \\
    DeepSeek-Coder-6.7B-Instruct & 32.91\% & 1.58\% & 9.15  & 33.75 \\
    DeepSeek-Coder-33B-Instruct & 22.29\% & 3.08\% & 6.94  & 22.55 \\
    Claude Sonnet 5.5 & 45.95\% & 22.25\% & 8.76 & 42.80 \\
    CodeAgent & 41.29\% & 16.15\% & 9.84 & 38.79 \\
    LAURA & 38.74\% & 22.23\% & 9.61  & 41.25 \\
    CodeReviewer & 1.13\% & 28.24\% & 9.74  & 24.07 \\
    DISCOREV & 0.54\% & 24.24\% & 10.64 & 36.81 \\
    LLaMA-Reviewer & 46.97\% & 25.53\% & 10.90 & 39.40 \\
    CuREV & 47.23\% & 24.71\% & 10.17 & 37.73 \\
    \midrule
    \TECH{} & \textbf{51.69\%} & \textbf{31.34\%} & \textbf{12.71} & \textbf{49.52} \\
    \bottomrule
    \end{tabular}

    }
\end{table*}

\Design{}
This RQ compares \TECH{} with established baselines under a controlled and unified evaluation setting.
All approaches are evaluated using the same code diffs; when supported, identical function-level context is additionally provided; otherwise, the original input configuration is retained. For prompting-based baselines, we adopt the same prompt as \TECH{} to eliminate confounding effects from prompt design. To ensure compatibility with our evaluation protocol, we adapt CodeReviewer and DISCOREV to produce structured outputs while preserving their original review content.
For LLaMA-Reviewer, we use the same base model as the SFT stage of \TECH{} (Sec.~\ref{4_implementation}) and report results only for this updated variant.
Outputs that do not conform to the required structured format are assigned zero scores across all metrics. Unless otherwise specified, decoding settings are kept consistent across baselines to control for generation stochasticity.
Finally, for detailed analysis, we select the representative approaches from both categories and examine their performance across rule dimensions.

\ResultAndAnalysis{}
Table~\ref{tab:rq1} summarizes the overall performance of \TECH{} and representative code review baselines, while Table~\ref{tab:rq1_analysis} reports detailed results for Qwen2.5-Coder-14B-Instruct, Claude Sonnet 5.5, CodeAgent, LAURA, LLaMA-Reviewer, and \TECH{} across rule dimensions.
\begin{table*}[t]
  \centering
  \caption{Performance of different approaches on different rule dimensions. Texts in bold represent the best performance of the best approaches in each metric}
  \label{tab:rq1_analysis}
  \resizebox{\textwidth}{!}{
    \begin{tabular}{cccccc}
    \toprule
    \textbf{Rule Dimension} & \textbf{Approach} & \textbf{Location} & \textbf{Rule} & \textbf{BLEU} & \textbf{SentenceBERT} \\
    \midrule
    \multirow{6}[2]{*}{Security Vulnerability} & Qwen2.5-Coder-14B-Instruct & 53.73\% & \textbf{42.98\%} & 10.36 & 43.20 \\
    & Claude Sonnet 5.5 & 60.53\% & 27.41\% & 9.01 & 46.86 \\
    & CodeAgent	& 55.26\% &	40.35\%	& 10.81 &	47.78 \\
          & LAURA & 45.61\% & 21.71\% & 9.88  & 44.08 \\
          & LLaMA-Reviewer & 56.58\% & 19.08\% & 10.41 & 40.29 \\
          & \TECH{} & \textbf{63.82\%} & 16.89\% & \textbf{11.72} & \textbf{51.67} \\
    \midrule
    \multirow{6}[2]{*}{Code Defect} & Qwen2.5-Coder-14B-Instruct & 42.57\% & 18.93\% & 9.76  & 38.59 \\
    & Claude Sonnet 5.5 & 48.69\% & 27.53\% & 8.79 & 45.96 \\
    & CodeAgent &	42.55\%	& 26.36\% &	9.94	& 41.76\\
          & LAURA & 36.18\% & 27.24\% & 9.76  & 42.70 \\
          & LLaMA-Reviewer & 45.68\% & 27.34\% & 9.84  & 39.31 \\
          & \TECH{} & \textbf{49.54\%} & \textbf{32.44\%} & \textbf{11.41} & \textbf{50.28} \\
    \midrule
    \multirow{6}[2]{*}{Maintainability and Readability} & Qwen2.5-Coder-14B-Instruct & 41.12\% & 10.05\% & 9.93  & 37.19 \\
    & Claude Sonnet 5.5 & 43.60\% & 19.72\% & 8.73 & 41.08 \\
    & CodeAgent	 & 39.95\% & 	10.29\% & 	9.77	 & 37.06 \\
          & LAURA & 39.79\% & 20.49\% & 9.54  & 40.58 \\
          & LLaMA-Reviewer & 47.27\% & 25.94\% & 11.52 & 39.65 \\
          & \TECH{} & \textbf{52.28\%} & \textbf{32.66\%} & \textbf{13.49} & \textbf{49.27} \\
    \midrule
    \multirow{6}[2]{*}{Performance Issue} & Qwen2.5-Coder-14B-Instruct & 42.19\% & 0.78\% & 9.17  & 32.61 \\
    & Claude Sonnet 5.5 & \textbf{51.30\%} & \textbf{11.98\%} & 8.67 & 40.53 \\
    & CodeAgent & 	41.41\%	 & 2.08\%	 & 9.11	 & 32.91\\
          & LAURA & 36.98\% & 2.86\% & 9.14  & 36.39 \\
          & LLaMA-Reviewer & 44.27\% & 1.04\% & 9.55  & 33.36 \\
          & \TECH{} & 49.74\% & 3.39\% & \textbf{11.24} & \textbf{43.79} \\
    \midrule
    \multirow{6}[2]{*}{Overall} & Qwen2.5-Coder-14B-Instruct & 42.00\% & 13.67\% & 9.87  & 37.70 \\
    & Claude Sonnet 5.5 & 45.95\% & 22.25\% & 8.76 & 42.80 \\
    & CodeAgent	 & 41.29\%	 & 16.15\%	 & 9.84	 & 38.79\\
          & LAURA & 38.74\% & 22.23\% & 9.61  & 41.25 \\
          & LLaMA-Reviewer & 46.97\% & 25.53\% & 10.90 & 39.40 \\
          & \TECH{} & \textbf{51.69\%} & \textbf{31.34\%} & \textbf{12.71} & \textbf{49.52} \\
    \bottomrule
    \end{tabular}
    }
\end{table*}

As shown in Table~\ref{tab:rq1}, \TECH{} consistently outperforms both prompting-based and customized baselines across all reported metrics.
Specifically, \TECH{} achieves a Location accuracy of 51.69\%, corresponding to a 9.46\% relative improvement over the strongest baseline, CuREV.
For Rule accuracy, \TECH{} attains 31.34\%, yielding a 10.96\% relative improvement over CodeReviewer.
Collectively, these results suggest that \TECH{} is more effective in precisely localizing the target code lines and assigning appropriate rule categories.
In terms of comment quality, \TECH{} achieves a BLEU score of 12.71 (a 16.63\% improvement over LLaMA-Reviewer) and a SentenceBERT score of 49.52 (a 15.70\% improvement over Claude Sonnet 5.5). The consistent gains across syntactic and semantic metrics suggest that \TECH{} generates review comments that better align with reference feedback and are more suitable for practical use.

Across LLM baseline families, scaling effects are inconsistent, indicating that increased model capacity alone does not reliably improve review performance.
Within the Llama-3.1 family, scaling from 8B to 70B improves Location accuracy from 23.06\% to 38.20\%, Rule accuracy from 3.81\% to 14.52\%, and SentenceBERT from 17.56 to 31.02.
In contrast, Qwen2.5-Coder exhibits non-monotonic trends: scaling from 14B to 32B lowers Location accuracy from 42.00\% to 36.92\% and SentenceBERT from 37.70 to 31.64.
A similar degradation is observed for DeepSeek-Coder, where scaling from 6.7B to 33B reduces Location accuracy from 32.91\% to 22.29\% and SentenceBERT from 33.75 to 22.55.
One plausible explanation is instruction-following robustness: larger models may not adhere more consistently to task-specific instructions or output-format constraints, leading to ill-structured predictions and degraded performance.
Despite the inconsistent scaling behavior observed in the open-source baselines---and even against the frontier commercial LLM Claude Sonnet 5.5---\TECH{} maintains a clear advantage across all four metrics.
Therefore, we attribute this overall performance gap primarily to two factors.
First, the verifiable reward function used in the RL stage explicitly reinforces accurate line localization and correct rule categorization.
Moreover, the reward for comment generation combines BLEU and SentenceBERT to jointly capture syntactic overlap and semantic similarity, an aspect often underemphasized in prompting-based or customized approaches.
Second, alternative prompting-based approaches may lack sufficient domain-specific knowledge for high-precision code review, particularly when both fine-grained localization and correct categorization are required, making complex review scenarios difficult to handle.
Notably, CodeReviewer and DISCOREV achieve Location accuracies of only 1.13\% and 0.54\%, respectively, substantially lower than those of the other approaches.
Unlike the other approaches, which use before/after code with surrounding context and explicit line numbers, CodeReviewer and DISCOREV rely on their original diff-based input with a 512-token limit.
This input representation provides fewer explicit localization cues and less contextual information, potentially making it more difficult to identify the relevant code locations and thereby contributing to their lower Location accuracy.

As shown in Table~\ref{tab:rq1_analysis}, \TECH{} demonstrates robust overall improvements over Qwen2.5-Coder-14B-Instruct, Claude Sonnet 5.5, CodeAgent, LAURA, and LLaMA-Reviewer across most rule dimensions and evaluation metrics, indicating clear gains in both review localization and comment quality.
For the Security Vulnerability dimension, \TECH{} achieves the highest SentenceBERT score, improving from 47.78 under the strongest baseline, CodeAgent, to 51.67, which corresponds to an 8.13\% relative gain.
However, its Rule accuracy remains lower than that of Qwen2.5-Coder-14B-Instruct, with \TECH{} achieving 16.89\% versus 42.98\%, indicating that fine-grained vulnerability categorization remains challenging.
Beyond security, \TECH{} delivers broad and consistent gains on the Code Defect dimension, achieving the strongest overall performance among all baselines.
In particular, it achieves a Rule accuracy of 32.44\%, marking a 17.82\% improvement over Claude Sonnet 5.5, which attains 27.53\%.
A similar trend is observed for Maintainability and Readability, where \TECH{} increases the SentenceBERT score from 41.08 to 49.27, corresponding to a 19.94\% relative improvement.
These gains highlight its effectiveness in handling structurally and stylistically nuanced issues.
For the Performance Issue dimension, rule categorization remains challenging across evaluated approaches, reflecting the intrinsic difficulty of this category.
Even so, \TECH{} attains the strongest comment generation quality, improving BLEU from 9.55 to 11.24 with a 17.72\% relative gain, and increasing SentenceBERT from 40.53 to 43.79.
Taken together, these results indicate that \TECH{} represents a meaningful step toward more practical automated code review.
Nevertheless, its weaker Rule accuracy on Security Vulnerability suggests substantial room for improvement in security-specific rule discrimination, highlighting a promising direction for future research on security-oriented code review.

\begin{tcolorbox}[colback=gray!5,colframe=awesome]
    \textbf{RQ1 Summary}:
    \TECH{} achieves the best overall performance across all evaluated metrics, delivering relative improvements over the baselines ranging from 9.46\% to 9,472.22\% in Location accuracy, from 10.96\% to 1,888.34\% in Rule accuracy, from 16.63\% to 163.34\% in BLEU, and from 15.70\% to 182.01\% in SentenceBERT.
    Further analysis shows that \TECH{} delivers consistent performance gains across all rule dimensions (Security Vulnerability, Code Defect, Maintainability/Readability, and Performance Issue), as reflected in improvements on the most relevant evaluation metrics.
\end{tcolorbox}

\subsection{RQ2: What effect do verification-guided RL and reward function designs have on the performance of \TECH{}?}
\label{sec:rq2}

\Design{}
While \TECH{} demonstrates robust performance on the code-review task using a verifiable reward function, we further investigate the impact of reward formulation on the model's effectiveness.
In RL, the reward signal serves as the primary optimization objective, directly shaping learning dynamics; thus, its design is critical to final performance.
To this end, we conduct an ablation study to isolate the contributions of the specific components governing comment generation.
As defined in Equation~\ref{eq:comment}, the total reward for comment generation integrates both BLEU and SentenceBERT metrics.
These metrics are chosen to capture complementary dimensions of comment quality: BLEU quantifies lexical overlap with the ground truth, while SentenceBERT assesses semantic similarity.
To evaluate the individual contribution of each metric, we introduce two reward variants:
Equation~\ref{eq:bleu_only} isolates the BLEU metric:
\begin{equation}
\label{eq:bleu_only}
S_{\text{comment}} = \text{BLEU}(\text{predict}, \text{ground-truth})
\end{equation}
Conversely, Equation~\ref{eq:sentencebert_only} utilizes only the SentenceBERT metric:
\begin{equation}
\label{eq:sentencebert_only}
S_{\text{comment}} = \text{SentenceBERT}(\text{predict}, \text{ground-truth})
\end{equation}
All scores are normalized to the range $[0,1]$.
It is noteworthy that our ablation is limited to the comment generation reward.
We exclude location prediction and rule categorization from this variation because they serve as verifiable priors providing essential structural constraints; altering them would diminish experimental control by introducing confounding variance.
Crucially, to ensure valid comparisons, we maintain identical SFT-initialized model weights and constant RL hyperparameters across all RL variants, treating the reward formulation as the only independent variable.
Specifically, $\TECH{}_{\text{BLEU}}$ denotes the variant of \TECH{} that computes the comment-generation reward using only the BLEU metric (Equation~\ref{eq:bleu_only}), while $\TECH{}_{\text{SentenceBERT}}$ denotes the variant that relies exclusively on the SentenceBERT metric (Equation~\ref{eq:sentencebert_only}).

While these two variants ablate the composition of the comment-generation reward, a further question is whether verification-guided RL optimization itself is necessary, or whether encoding the same objective weights into supervised fine-tuning suffices. To examine this, we construct a multi-task SFT variant, denoted as $\TECH{}_{\text{MT-SFT}}$, trained on the same base model (Qwen2.5-Coder-7B-Instruct), dataset, and JSON schema. We partition each target response into four disjoint token groups---format, \texttt{line\_number}, \texttt{rule}, and \texttt{comment}---and minimize a weighted loss aligned with Equation~\ref{eq:reward}:
\begin{equation}
\label{eq:mt_sft}
\mathcal{L}_{\mathrm{MT\text{-}SFT}} = 0.10\,\mathcal{L}_{\mathrm{format}} + 0.15\,\mathcal{L}_{\mathrm{loc}} + 0.15\,\mathcal{L}_{\mathrm{rule}} + 0.60\,\mathcal{L}_{\mathrm{comment}},
\end{equation}
where each term is the mean token-level cross-entropy loss over its corresponding group, preventing longer comments from dominating the gradient. To ensure a fair comparison, we keep all training hyperparameters identical to those in the SFT stage of \TECH{}.

\ResultAndAnalysis{}
Table~\ref{tab:rq2} reports the performance of \TECH{} under different reward formulations and $\TECH{}_{\text{MT-SFT}}$.
\begin{table}[t]
\centering
\caption{Ablation results of \TECH{}. Texts in bold indicate the best performance achieved by any approach for each metric}
\label{tab:rq2}
    \begin{tabular}{ccccc}
    \toprule
    \textbf{Approach} & \textbf{Location} & \textbf{Rule} & \textbf{BLEU} & \textbf{SentenceBERT} \\
    \midrule
    \TECH{} & \textbf{51.69\%} & \textbf{31.34\%} & 12.71  & \textbf{49.52 } \\
    $\TECH{}_{BLEU}$ & 51.12\% & 30.95\% & \textbf{13.06 } & 46.36  \\
    $\TECH{}_{SentenceBERT}$ & 49.87\% & 29.52\% & 11.94  & 46.99  \\
    $\TECH{}_{MT-SFT}$ & 49.65\% & 25.96\% & 11.46 & 40.57 \\
    \bottomrule
    \end{tabular}
\end{table}

As shown in the table, the full \TECH{} model achieves the best overall performance on Location accuracy (51.69\%), Rule accuracy (31.34\%), and SentenceBERT (49.52), while maintaining competitive performance on BLEU. In contrast, $\TECH{}_{\text{BLEU}}$ attains the highest BLEU score (13.06), whereas $\TECH{}_{\text{SentenceBERT}}$ performs weakest overall among the RL variants.
Compared with $\TECH{}_{\text{SentenceBERT}}$, \TECH{} yields consistent improvements of 3.65\% in Location accuracy, 6.14\% in Rule accuracy, 6.41\% in BLEU, and 5.40\% in SentenceBERT. These results indicate that relying solely on semantic similarity as a reward signal is insufficient for effective code review and that incorporating syntactic information provides more informative supervision. Although $\TECH{}_{\text{BLEU}}$ slightly outperforms \TECH{} in BLEU by 2.76\%, it lags behind \TECH{} on all other metrics.
More importantly, compared with $\TECH{}_{\text{BLEU}}$, the full \TECH{} model improves Location accuracy by 1.13\%, Rule accuracy by 1.25\%, and SentenceBERT by 6.82\%, while preserving comparable BLEU performance. This demonstrates that augmenting syntactic similarity with semantic similarity produces a more balanced reward signal, enhancing semantic alignment without sacrificing surface-level fluency.
Further, we observe an unusual drop in Location and Rule for the single-metric variants, particularly $\TECH{}_{\text{SentenceBERT}}$, even though the ablation only modifies the comment-generation reward.
One possible explanation is that RL optimization remains coupled across stages, and a single-metric reward may bias updates toward the most directly rewarded aspect of comment quality, providing weaker indirect pressure on upstream discrete decisions.
This tendency can be stronger for $\TECH{}_{\text{SentenceBERT}}$ because a SentenceBERT-only reward is relatively permissive for many semantically plausible comments and thus encourages updates that prioritize comment semantics, which can indirectly degrade Location/Rule learning under shared representations.

Compared with $\TECH{}_{\text{MT-SFT}}$, \TECH{} yields relative improvements of 4.12\% in Location accuracy, 20.73\% in Rule accuracy, 10.91\% in BLEU, and 22.06\% in SentenceBERT, and even both single-metric RL variants surpass $\TECH{}_{\text{MT-SFT}}$ across all four metrics. These results indicate that optimizing sequence-level review outcomes via RL provides clear additional gains beyond multi-task SFT, particularly in rule categorization and semantic comment alignment.
Overall, these results provide evidence that verification-guided RL with a reward jointly modeling syntactic and semantic similarity outperforms both $\TECH{}_{\text{MT-SFT}}$ and single-metric RL variants, leading to more balanced and effective code review performance.

\begin{tcolorbox}[colback=gray!5,colframe=awesome]
    \textbf{RQ2 Summary}:
    The ablation results demonstrate that single-metric rewards bias learning and degrade localization and rule categorization, whereas jointly modeling syntactic and semantic similarity provides a more balanced reward signal, yielding stronger and more stable performance across all evaluation metrics.
    Moreover, all RL variants consistently outperform multi-task SFT ($\TECH{}_{\text{MT-SFT}}$), particularly in rule categorization and comment quality, highlighting the added value of sequence-level RL optimization.
\end{tcolorbox}

\subsection{RQ3: How does \TECH{} perform in human and LLM-assisted evaluation?}
\label{sec:rq3}
\Design{}
Although the four automated evaluation metrics quantify lexical and semantic differences between generated comments and the target, they could fail to capture substantive semantic discrepancies.
To provide a more comprehensive assessment of the quality of review comments produced by different approaches, we conducted a rigorous human and LLM-assisted evaluation.

Following prior work~\cite{mu2023developer, yu2024fine, sghaier2025harnessing}, we randomly selected 384 instances from the 14,721-instance test set.
This sample size achieves a 95\% confidence level with a margin of error below 5\%.
To ensure representativeness across different types of issues, we further employed proportional stratified random sampling over four rule dimensions, randomly selecting instances within each stratum.
This procedure yielded 1,920 generated comments for evaluation across five approaches (i.e., CodeAgent, LAURA, LLaMA-Reviewer, Claude Sonnet 5.5, and \TECH{}).
Consistent with previous studies~\cite{sghaier2025harnessing}, we adopted a reference-free evaluation protocol, which enables evaluators to exercise subjective judgment, recognize reasonable comments that do not necessarily match the reference, assess additional dimensions (e.g., readability), and mitigate biases arising from low-quality references.
We recruited two participants with more than five years of software development experience, neither of whom is a co-author of this paper.
Both evaluators independently assessed all 1,920 generated comments and were blind to the source of each comment.
Each comment was assessed along three dimensions:
(1) \textbf{Readability}, reflecting the fluency, clarity, specificity, and overall ease of understanding of the generated review comments;
(2) \textbf{Accuracy}, reflecting whether the comments explicitly identify code issues rather than providing vague statements, as well as whether they contain incorrect suggestions;
and (3) \textbf{Relevance}, reflecting whether the comments are relevant to the target issue categories.
All ratings were assigned on a 5-point Likert scale: 1 for poor, 2 for marginal, 3 for acceptable, 4 for good, and 5 for excellent.
Inter-rater reliability was measured using Cohen’s kappa~\cite{mchugh2012interrater}, yielding a coefficient of 0.68, which indicates substantial agreement and confirms the reliability of the annotations.
To enable scalable semantic assessment, we further adopt an LLM-as-a-judge evaluation following prior studies~\cite{jiang2025deep, tufano2024code, sun2025bitsai}, using GPT-5.4-mini as the evaluator.
For each test instance, the evaluator is given the corresponding code change, relevant context, the generated comments, and the evaluation rubric (Readability, Accuracy, and Relevance).
The identity of the generation approach is hidden from the evaluator.
It then assigns a score on the same 5-point Likert scale used in the human evaluation.
The temperature is set to 0 to improve reproducibility.
To facilitate comparison with the human evaluation, we apply this evaluation to the same 384 instances.

Motivated by prior work~\cite{10.1145/3762183}, we conducted an additional criterion-based human evaluation on the same 384 test instances to assess the validity and informativeness of generated comments beyond textual similarity to the ground truth.
We considered three criteria: \emph{Applicability}, \emph{Semantic Equivalence}, and \emph{Presence of Explanation}.
Applicability~\cite{li2022automating, tufano2022using, 10.1145/3762183} assesses whether a generated comment is applicable to the submitted code change given its context.
Semantic Equivalence~\cite{li2022automating, tufano2022using, 10.1145/3762183} assesses whether it conveys the same review intent as the ground-truth comment.
Presence of Explanation~\cite{kononenko2016code, turzo2024what, rahman2022example, 10.1145/3762183} assesses whether an applicable but semantically non-equivalent comment provides an explicit rationale for its feedback.
The criteria were evaluated sequentially.
For Applicability, two evaluators independently assessed the outputs of all five approaches on 100 randomly sampled instances without access to the ground-truth comments, achieving a Cohen’s $\kappa$ of 0.84.
After resolving disagreements and calibrating their interpretation of the criterion, one evaluator assessed the remaining instances.
Semantic Equivalence was then evaluated for all outputs.
The two evaluators independently assessed the same 100 instances with access to the ground-truth comments, achieving a Cohen’s $\kappa$ of 0.84; after disagreement resolution, one evaluator assessed the remaining instances.
Finally, Presence of Explanation was evaluated only for comments judged applicable but not semantically equivalent.
Of the 500 comments generated for the initial 100 instances, 273 met this condition and were independently assessed by both evaluators, yielding a Cohen’s $\kappa$ of 0.88.
After resolving disagreements, one evaluator assessed all remaining eligible comments.

\begin{table}[ht]
\centering
\tabcolsep=4pt
\caption{Results of the human and LLM-assisted evaluation of \TECH{} and baselines on the CodeReviewer dataset}
\label{tab:rq3}

\resizebox{.85\width}{!}{
\begin{tabular}{llcccc}
\toprule

\multirow{2}{*}{\textbf{Metric}}
& \multirow{2}{*}{\textbf{Approach}}
& \multicolumn{2}{c}{\textbf{Human}}
& \multicolumn{2}{c}{\textbf{GPT-5.4-mini}} \\

\cmidrule(lr){3-4}
\cmidrule(lr){5-6}

&
& \textbf{Avg.}
& \textbf{Std.}
& \textbf{Avg.}
& \textbf{Std.} \\

\midrule

\multirow{5}{*}{Readability}
& CodeAgent       & 3.50 & 1.48 & 3.34 & 0.79 \\
& LAURA           & 3.61 & 0.91 & 3.37 & 0.83 \\
& LLaMA-Reviewer  & 3.43 & 0.93 & 3.36 & 0.85 \\
& Claude Sonnet 5.5 & 3.50 & 1.26 & 3.35 & 0.81 \\
& \TECH{}         & \textbf{3.70} & 1.01 & \textbf{3.47} & 0.75 \\

\midrule

\multirow{5}{*}{Accuracy}
& CodeAgent       & 2.92 & 1.39 & 2.37 & 1.21 \\
& LAURA           & 3.49 & 0.98 & 2.50 & 1.21 \\
& LLaMA-Reviewer  & 3.09 & 0.97 & 2.49 & 1.32 \\
& Claude Sonnet 5.5 & 3.18 & 1.34 & 2.46 & 1.17 \\
& \TECH{}         & \textbf{3.96} & 0.96 & \textbf{2.73} & 1.27 \\

\midrule

\multirow{5}{*}{Relevance}
& CodeAgent       & 2.64 & 1.56 & 2.19 & 1.38 \\
& LAURA           & 2.69 & 1.44 & 2.83 & 1.37 \\
& LLaMA-Reviewer  & 2.91 & 1.35 & 2.85 & 1.46 \\
& Claude Sonnet 5.5 & 2.77 & 1.42 & 2.77 & 1.39 \\
& \TECH{}         & \textbf{3.80} & 1.11 & \textbf{3.12} & 1.41 \\

\bottomrule
\end{tabular}
}
\end{table}

\begin{table*}[t]
  \centering
  \caption{Criterion-based human evaluation results of \TECH{} and baselines on the CodeReviewer dataset}
  \label{tab:rq3_extension}
  \resizebox{.85\textwidth}{!}{
    \begin{tabular}{cccc}
    \toprule
    \textbf{Approach}
    & \textbf{Applicability}
    & \textbf{Semantic Equivalence}
    & \textbf{Presence of Explanation} \\
    \midrule
    CodeAgent
    & 66.15\% (254/384)
    & 13.80\% (53/384)
    & 71.14\% (143/201) \\

    LAURA
    & 63.80\% (245/384)
    & 15.36\% (59/384)
    & 74.73\% (139/186) \\

    LLaMA-Reviewer
    & 62.24\% (239/384)
    & 16.41\% (63/384)
    & 67.61\% (119/176) \\

    Claude Sonnet 5.5
    & 64.84\% (249/384)
    & 15.10\% (58/384)
    & 78.53\% (150/191) \\

    \midrule
    \TECH{}
    & \textbf{68.75\%} (264/384)
    & \textbf{20.83\%} (80/384)
    & \textbf{81.52\%} (150/184) \\
    \bottomrule
    \end{tabular}
  }

  \vspace{2pt}
  \begin{minipage}{.85\textwidth}
    \footnotesize
    \textit{Note:} For Presence of Explanation, the denominator includes only comments judged applicable but not semantically equivalent. Bold values indicate the best performance for each metric.
  \end{minipage}
\end{table*}

\begin{figure}
    \centering
    \includegraphics[width=\linewidth]{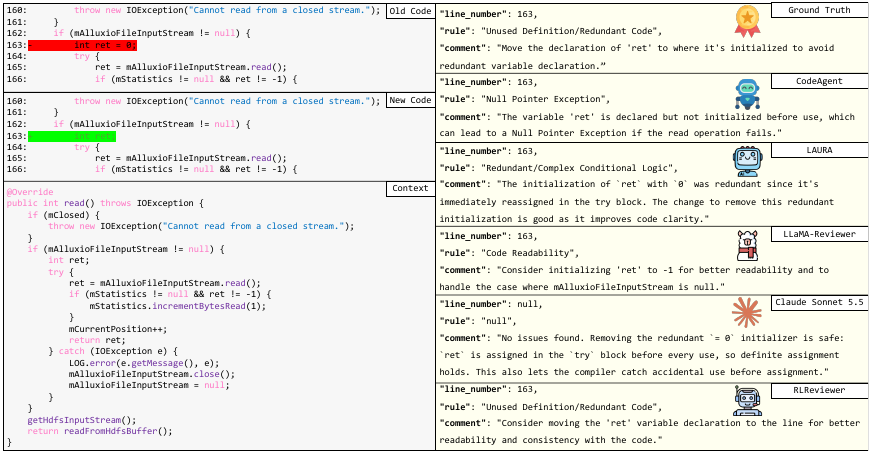}
    \caption{An example of generated comments by \TECH{} and baselines}
    \label{fig:case_study}
\end{figure}

\ResultAndAnalysis{}
Table~\ref{tab:rq3} reports the human and LLM-assisted evaluation results for \TECH{} and baseline approaches, CodeAgent, LAURA, LLaMA-Reviewer, and Claude Sonnet 5.5.
Table~\ref{tab:rq3_extension} shows the criterion-based human evaluation results for \TECH{} and baselines.
Figure~\ref{fig:case_study} presents a representative example comparing the review comments generated by \TECH{} with those produced by baseline approaches in terms of comprehensibility.

As shown in Table~\ref{tab:rq3},
\TECH{} consistently outperforms all baselines across the three dimensions (i.e., Readability, Accuracy, and Relevance) in the human and LLM-assisted evaluation. In human evaluation, \TECH{} achieves average scores of 3.70, 3.96, and 3.80, respectively.
Compared with LAURA, \TECH{} delivers relative improvements of 2.60\%, 13.62\%, and 41.25\% on Readability, Accuracy, and Relevance;
relative to LLaMA-Reviewer, the corresponding gains are 8.02\%, 28.28\%, and 30.58\%.
For CodeAgent, the relative improvements are 5.71\%, 35.62\%, and 43.94\%; for Claude Sonnet 5.5, the corresponding gains are 5.71\%, 24.53\%, and 37.18\%.
These results indicate that \TECH{} produces review comments that better align with human judgments, particularly in comment correctness and rule-category identification from code diffs, and its lower standard deviations on Accuracy and Relevance further suggest more consistent performance across instances.
Notably, LAURA (i.e., DeepSeek-V3) outperforms LLaMA-Reviewer (i.e., Qwen2.5-Coder-7B-Instruct) in human-evaluated Readability and Accuracy by 5.25\% and 12.90\%, respectively, indicating that stronger backbone models can substantially enhance the quality of generated review comments (with a similar pattern observed for Claude Sonnet 5.5).
However, this advantage does not translate into better rule-category identification: LLaMA-Reviewer, benefiting from SFT toward structured outputs, attains higher scores on the Relevance dimension.
Building upon LLaMA-Reviewer, \TECH{} further introduces an RL stage with a verifiable reward function, which explicitly optimizes review-line localization, rule categorization, and the syntactic and semantic quality of generated comments.
This additional optimization enables \TECH{} to surpass LLaMA-Reviewer as well as stronger-backbone baselines such as LAURA and Claude Sonnet 5.5, thereby highlighting the effectiveness of our RL-based, verifiability-driven training strategy.
In the LLM-assisted evaluation, \TECH{} achieves the highest scores across all three dimensions, with 3.47, 2.73, and 3.12 for Readability, Accuracy, and Relevance, respectively. Compared with the strongest baseline on each dimension, \TECH{} improves by 0.10, 0.23, and 0.27 points, respectively, with larger improvements observed in Accuracy and Relevance.
This consistent advantage in the human and LLM-assisted evaluation further suggests that the improvements of \TECH{} extend beyond surface-level generation quality and reflect genuine gains in code review effectiveness.

As shown in Table~\ref{tab:rq3_extension}, the criterion-based human evaluation results further demonstrate the effectiveness of \TECH{} in generating high-quality code review comments.
In terms of Applicability, \TECH{} produces 264 applicable comments (68.75\%), outperforming CodeAgent, Claude Sonnet 5.5, LAURA, and LLaMA-Reviewer by 2.60, 3.91, 4.95, and 6.51 percentage points, respectively, indicating its stronger ability to identify valid review issues.
More importantly, \TECH{} achieves the best performance on Semantic Equivalence, with 80 comments (20.83\%) matching the ground-truth reviews, compared with 63, 59, 58, and 53 for LLaMA-Reviewer, LAURA, Claude Sonnet 5.5, and CodeAgent, respectively.
This corresponds to 17--27 additional comments that capture developers' intended review concerns, suggesting that \TECH{} is more effective at identifying the specific review intention rather than merely generating applicable feedback.
\TECH{} also performs best on Presence of Explanation: 81.52\% (150/184) of its applicable but semantically non-equivalent comments provide an explicit rationale, exceeding the baselines by 2.99--13.91 percentage points.
This suggests that even when \TECH{} identifies an issue different from the ground-truth review, its feedback includes an explicit rationale.
Overall, \TECH{} consistently achieves the best performance across all three criteria, demonstrating its ability to generate review comments that are applicable, better aligned with developers' intended concerns, and more informative through explicit explanations.

As shown in Figure~\ref{fig:case_study},
``Old Code'' refers to the code prior to the commit, where statements highlighted with a red background indicate deleted code in the commit.
``New Code'' denotes the code after the commit, with statements highlighted with a green background representing newly added code.
``Context'' corresponds to the function-level code containing the committed lines, which is provided to enrich the information available for interpreting the code diff.
This example highlights the superior clarity of the review comment generated by \TECH{} compared with state-of-the-art approaches when addressing the same code issue.
In this case, the reviewer recommends declaring \texttt{ret} at its point of initialization to avoid a redundant definition.
\TECH{} correctly identifies the underlying review rule and recommends moving the variable declaration to the line where it is initialized, aligning with the reviewer’s intent.
In contrast, CodeAgent incorrectly labels the issue as a Null Pointer Exception and falsely claims that the ``ret'' variable may be used uninitialized.
LAURA misclassifies the rule category and produces a comment that merely describes the behavioral change.
LLaMA-Reviewer also predicts an incorrect rule category and suggests initializing the variable with a constant, which directly conflicts with the patch’s goal of avoiding such a change.
Claude Sonnet 5.5 reports no issues, overlooking the redundant variable declaration.

\begin{tcolorbox}[colback=gray!5,colframe=awesome]
    \textbf{RQ3 Summary}:
    In the human and LLM-assisted evaluation, \TECH{} outperforms the baseline approaches across all three dimensions: Readability, Accuracy, and Relevance.
    In the criterion-based human evaluation, \TECH{} also achieves the best performance across all three criteria: Applicability, Semantic Equivalence, and Presence of Explanation.
    Overall, these complementary evaluation results demonstrate the effectiveness of \TECH{} in generating high-quality review comments that help developers accurately identify and better understand code issues.
\end{tcolorbox}

\section{Discussion}
\label{sec:discussion}

\subsection{\TECH{} Generalization to an Unseen Dataset}
\label{sec:unseen_dataset}

\begin{table*}[ht]
\centering
\caption{Experimental results of \TECH{} and baselines on the unseen dataset}
\label{tab:6_dis_unseen_performance}
\resizebox{.75\textwidth}{!}{
\begin{tabular}{ccccc}
\toprule
\textbf{Approach} & \textbf{Location} & \textbf{Rule} & \textbf{BLEU} & \textbf{SentenceBERT} \\
\midrule
Llama-3.1-8B-Instruct           & 15.70\% & 4.40\%  & 4.65  & 15.46 \\
Llama-3.1-70B-Instruct          & 14.70\% & 6.90\%  & 5.73  & 19.58 \\
Qwen2.5-Coder-7B-Instruct       & 15.60\% & 5.80\%  & 6.52  & 21.77 \\
Qwen2.5-Coder-14B-Instruct      & 23.20\% & 12.40\% & 8.36  & 28.81 \\
Qwen2.5-Coder-32B-Instruct      & 4.60\%  & 2.30\%  & 1.26  & 4.38  \\
DeepSeek-Coder-6.7B-Instruct    & 20.80\% & 1.70\%  & 9.11  & 32.62 \\
DeepSeek-Coder-33B-Instruct     & 24.90\% & 3.90\%  & 8.54  & 31.23 \\
Claude Sonnet 5.5          & 28.50\% & 15.50\% & 8.52 & 37.72 \\
CodeAgent                       & 28.20\% & 21.40\% & 8.79  & 38.41 \\
LAURA                           & 28.70\% & 24.40\% & 9.18  & 38.67 \\
CodeReviewer                    & 1.30\%  & 21.40\% & 9.64  & 26.60 \\
DISCOREV                   & 0.30\% & 21.60\% & 9.68 & 30.71 \\
LLaMA-Reviewer                  & 30.60\% & 23.30\% & 9.80  & 34.03 \\
CuREV                      & 30.10\% & 23.70\% & 9.34 & 33.66 \\
\midrule
\TECH{}                      & \textbf{32.70\%} & \textbf{27.30\%} & \textbf{11.87} & \textbf{45.60} \\
\bottomrule
\end{tabular}
}
\end{table*}

RQ1 evaluates the overall effectiveness of \TECH{} on the CodeReviewer dataset.
However, the CodeReviewer dataset is constructed from historical public GitHub data, and pretrained LLMs may have encountered some of its repositories or review records during training.
To reduce the potential influence of prior data exposure, we construct a temporally independent test set collected after the public release of DeepSeek-V3 on December 26, 2024~\cite{deepseek_v3_release}.
Following the data sources and basic collection procedure of previous works~\cite{li2022automating, guo2024exploring}, we collect pull requests created between May and June 2026 and their associated review records from public GitHub repositories.
Since Claude Sonnet 5.5 (September 2026) is the only evaluated model released after this window, any potential data exposure would favor it over \TECH{}.
After removing invalid comments and instances that cannot be reliably aligned with their corresponding code changes, we apply the same structured processing pipeline used for the original test set to obtain the review location, rule category, and refined comment for each instance.
We then randomly sample 1,000 instances~\cite{yu2024fine} to form the unseen dataset.
All model parameters, prompt templates, and hyperparameters are fixed prior to evaluation, without any adaptation to the unseen dataset.
We use the same automatic evaluation metrics as in RQ1.
In addition, following the same LLM-as-a-judge protocol as in RQ3, we evaluate the comments generated by all five approaches on all 1,000 unseen instances.

As shown in Table~\ref{tab:6_dis_unseen_performance}, \TECH{} achieves the best performance across all four evaluation metrics on the unseen dataset.
Its Location accuracy and Rule accuracy reach 32.70\% and 27.30\%, respectively, corresponding to relative improvements of 6.86\% over LLaMA-Reviewer and 11.89\% over LAURA, the best-performing baselines for the respective metrics.
For generated comments, \TECH{} obtains a BLEU score of 11.87 and a SentenceBERT score of 45.60, outperforming LLaMA-Reviewer and LAURA, the strongest baselines for the two metrics, by 21.12\% and 17.92\%, respectively.
These consistent gains indicate that \TECH{} remains more effective in localizing reviewed code, identifying the associated rule category, and generating comments aligned with reference feedback on newly collected data.
As shown in Table~\ref{tab:6_dis_unseen_judge}, \TECH{} achieves the highest LLM-assisted evaluation scores in all three dimensions.
Specifically, \TECH{} obtains 3.57 for Readability, 2.77 for Accuracy, and 3.02 for Relevance, exceeding the strongest baseline by 0.13, 0.27, and 0.28 points, respectively.
The larger gains in Accuracy and Relevance indicate that the primary benefit of \TECH{} lies in more accurate issue identification and better alignment of generated comments with the relevant review rules.
Overall, these evaluation results on the unseen dataset provide additional evidence for the effectiveness of \TECH{} in generating high-quality code review comments.
\begin{table}[ht]
\centering
\tabcolsep=4pt
\caption{Results of the LLM-assisted evaluation of \TECH{} and baselines on the unseen dataset}
\label{tab:6_dis_unseen_judge}
\resizebox{0.85\width}{!}{
\begin{tabular}{llcc}
\toprule
\textbf{Metric} & \textbf{Approach} & \textbf{Avg.} & \textbf{Std.} \\
\midrule

\multirow{5}[2]{*}{Readability}
& CodeAgent       & 3.44 & 0.92 \\
& LAURA           & 3.44 & 0.76 \\
& LLaMA-Reviewer  & 3.08 & 0.90 \\
& Claude Sonnet 5.5 & 3.34 & 0.86 \\
& \TECH{}         & \textbf{3.57} & 0.74 \\

\midrule

\multirow{5}[2]{*}{Accuracy}
& CodeAgent       & 2.50 & 1.25 \\
& LAURA           & 2.35 & 1.15 \\
& LLaMA-Reviewer  & 2.06 & 1.12 \\
& Claude Sonnet 5.5 & 2.36 & 1.18 \\
& \TECH{}         & \textbf{2.77} & 1.31 \\

\midrule

\multirow{5}[2]{*}{Relevance}
& CodeAgent       & 2.67 & 1.40 \\
& LAURA           & 2.74 & 1.32 \\
& LLaMA-Reviewer  & 2.56 & 1.38 \\
& Claude Sonnet 5.5 & 2.39 & 1.24 \\
& \TECH{}         & \textbf{3.02} & 1.37 \\

\bottomrule
\end{tabular}
}
\end{table}

\begin{figure}[htb]
    \centering
    \includegraphics[width=0.65\linewidth]{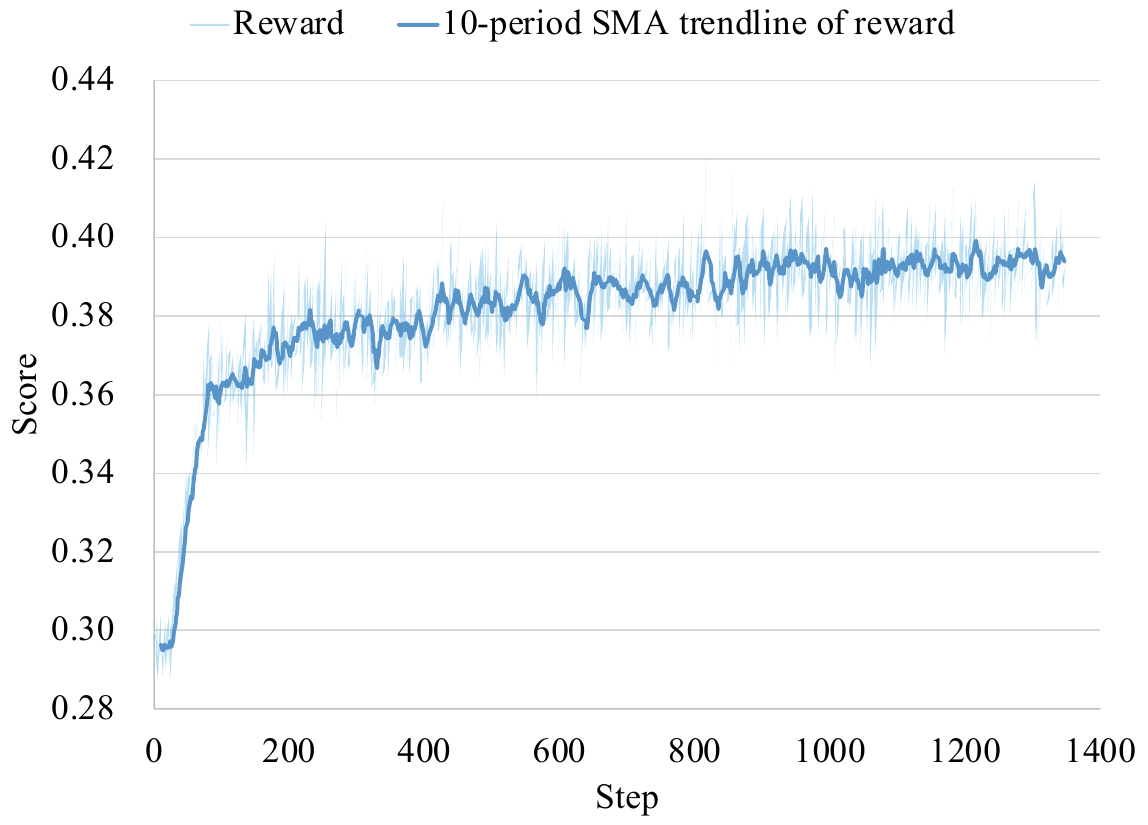}
    \caption{Average training reward score during the RL stage}
    \label{fig:reward_curve}
\end{figure}

\subsection{Analysis of RL Optimization Dynamics}
To analyze policy learning dynamics and assess the stability of RL optimization, we track the model’s average reward throughout training. Figure~\ref{fig:reward_curve} plots the reward at each training step, together with a 10-step simple moving average (SMA) to highlight the overall trend.
Each SMA point represents the mean reward over the current step and the preceding nine steps; the first nine steps are omitted as they do not form a complete window.

The figure illustrates that training starts with an average reward of approximately 0.29, indicating that the model initialized via SFT achieves only modest performance under the proposed reward function. During the early phase (steps 0–200), the reward increases rapidly, reflecting fast policy improvement as the model adapts to the objective and learns to better localize review targets, assign appropriate rule categories, and generate more informative comments. Beyond this stage, the reward continues to increase at a slower rate and gradually stabilizes around 0.39–0.40, suggesting convergence to a stable policy with diminishing marginal gains from further updates.
The SMA curve further emphasizes this smooth upward progression and subsequent stabilization by suppressing short-term variance.
Notably, the training process exhibits no pronounced oscillations or abrupt reward collapses, which are frequently observed in unstable RL settings.
This behavior indicates stable optimization and reliable convergence under our training configuration and reward design.
Overall, these results demonstrate that \TECH{} yields progressive and consistent improvements in review localization, rule categorization, and comment generation in alignment with the designed reward signal.

\subsection{Performance Analysis of \TECH{} across Different Languages}
\begin{table}[t]
  \centering
  \caption{Performance of \TECH{} across different languages}
  \label{tab:discussion}
    \begin{tabular}{ccccc}
    \toprule
    \textbf{Language} & \textbf{Location} & \textbf{Rule} & \textbf{BLEU} & \textbf{SentenceBERT} \\
    \midrule
    Java  & 52.92\% & 34.56\% & 12.83 & 49.85 \\
    C++   & 49.11\% & 27.54\% & 12.34 & 47.68 \\
    JavaScript & 46.79\% & 26.41\% & 12.37 & 45.97 \\
    C\#   & 55.47\% & 31.45\% & 12.59 & 49.51 \\
    Go    & 49.85\% & 30.99\% & 12.84 & 49.52 \\
    Python & 51.27\% & 33.95\% & 12.80 & 51.48 \\
    C     & 47.70\% & 28.95\% & 12.03 & 50.67 \\
    Ruby  & 53.03\% & 24.44\% & 12.79 & 47.99 \\
    PHP   & 59.52\% & 28.21\% & 12.79 & 49.41 \\
    \midrule
    Overall & 51.69\% & 31.34\% & 12.71 & 49.52 \\
    \bottomrule
    \end{tabular}
\end{table}

To assess whether \TECH{} generalizes effectively across different programming languages, we further stratify the test set by programming language.
This breakdown is important because automated code review models can be sensitive to language-specific syntax, idioms, and ecosystem conventions; an approach that performs well only for a narrow subset of languages would offer limited practical utility.
For each language, we report the same metrics used throughout the paper, including Location accuracy for review localization, Rule accuracy for rule categorization, and BLEU and SentenceBERT for comment quality.
Table~\ref{tab:discussion} shows the performance of \TECH{} across different languages.

As shown in Table~\ref{tab:discussion}, \TECH{} tends to exhibit language-dependent variations in localization and rule categorization performance, suggesting that certain languages benefit more from the proposed modeling and reward design. Location accuracy ranges from 46.79\% to 59.52\%, with PHP achieving the highest performance and JavaScript the lowest. Similarly, Rule accuracy varies from 24.44\% to 34.56\%, where Java and Python show clear advantages, while Ruby remains comparatively more challenging. These variations indicate that language-specific characteristics can influence the model’s ability to localize review targets and assign correct rule categories precisely.
In contrast, comment quality remains comparatively stable across languages.
BLEU scores exhibit only modest variation (12.03–12.84), indicating that lexical fluency is largely insensitive to programming language. SentenceBERT scores are likewise consistent (45.97–51.48), staying close to the overall average (49.52) and reflecting robust semantic alignment across different language ecosystems.
Although Python achieves the highest SentenceBERT score and JavaScript the lowest, the overall differences remain limited.
Taken together, these results suggest that while \TECH{} may derive language-specific advantages in localization and rule categorization, likely due to differences in syntax, tooling, or dataset composition, it maintains stable and reliable comment generation quality across all evaluated languages.
This balance indicates that \TECH{} preserves strong cross-language generalization in comment generation while adapting its structured decision-making to language-specific contexts.

\subsection{Positioning \TECH{} in the Industrial and Agentic Code Review Landscape}
\label{sec:industrial_landscape}

Recent industrial and agentic code review systems, including Greptile~\cite{greptile}, Qodo~\cite{qodo}, Gitar~\cite{sonarsource}, CodeRabbit AI~\cite{coderabbit}, RovoDev Code Reviewer~\cite{tantithamthavorn2026rovodev}, AutoCommenter~\cite{vijayvergiya2024ai}, and Claude Code~\cite{claudecodereview}, have advanced automated code review through capabilities such as repository-level context acquisition, multi-file reasoning, and tool integration.
However, advances in system-level orchestration do not eliminate the need for accurate underlying review decisions.
For example, an in-the-wild study of CodeRabbit reported a 56.3\% rejection rate, with false positives and misalignment with coding practices among the contributing factors~\cite{lin2026agentic}, while terminal-based review agents incur substantial exploration and validation overhead~\cite{charoenwet2026agentic}.
\TECH{} addresses a complementary model-level challenge through verification-guided RL that jointly optimizes issue localization, rule categorization, and comment generation. Its objective is to improve the underlying reviewer model rather than develop another end-to-end review agent.

Alongside advances in coding agents, task-specific model training remains an active research direction in software engineering~\cite{gou2026certicoder, yin2026aligning, crupi2026improving, tian2026orthcoder}.
Its industrial relevance is further demonstrated by recent efforts to customize frontier LLMs for enterprise-specific software engineering needs~\cite{kini2026customizing}.
Specialized models are particularly relevant to organizations requiring self-hosted deployment, customized review guidelines, code privacy, or greater control over inference resources. Within our evaluated setting, a 7B instantiation of \TECH{} outperforms larger open-source and frontier commercial baselines across automated and human evaluations, demonstrating the potential of task-specific optimization to improve compact reviewer models.
Such models can potentially operate independently or serve as specialized components within broader agentic review architectures.

Full pull-request evaluations assess the combined effectiveness of model capabilities, repository-level context retrieval, external tools, and workflow orchestration. In contrast, our controlled diff- and function-level setting enables the investigation of model-level improvements under comparable information constraints. This setting also targets the practically important capability of producing precisely localized review feedback, as recent empirical evidence suggests that hunk-level comments are more likely to lead to code revisions than broader file-level feedback~\cite{sun2026does}. Nevertheless, our findings do not establish end-to-end effectiveness in production environments, where cross-file dependencies, issue prioritization, and false-positive control remain important challenges. Future work could integrate \TECH{} with repository-level retrieval, agentic orchestration, and executable SAST/CI feedback to investigate the benefits of combining model-level optimization with system-level automation.

\section{Threats to Validity}
\textbf{Internal Validity}.
A potential threat to internal validity is data leakage in LLMs, as they are trained on open-source projects and may have previously encountered some test instances.
To mitigate this risk, in addition to the original CodeReviewer test set, we construct a high-quality, temporally independent unseen test set to evaluate \TECH{}.
The consistent performance of \TECH{} on this test set provides further evidence that its effectiveness is unlikely to stem solely from memorization, particularly given the complexity of the code-review task, a concern that has been acknowledged in prior LLM studies~\cite{geng2024large, nashid2023retrieval}.
Another potential threat stems from the inherent randomness in LLM inference.
To address this, we set the temperature to 0, ensuring stable responses and facilitating reproducibility in future research.

\textbf{External Validity}.
A potential threat to external validity concerns the breadth of our evaluation.
Our evaluation covers both the original CodeReviewer test set and a newly collected temporally independent test set, allowing us to assess \TECH{} across both established and more recent code review data.
Nevertheless, our current experiments primarily focus on code changes augmented with function-level context.
Recent benchmarks have broadened code review evaluation to incorporate richer development context, repository-level information, and behaviorally verifiable assessment~\cite{hu2026benchmarking, guo2025codefuse, zhang2026code}.
Consequently, the extent to which our findings generalize to settings involving issue- and pull-request-level context, broader repository information, or agent-level evaluation with executable validation remains to be established.
Evaluating \TECH{} under these broader settings, and adapting its structured localization--rule--comment formulation where necessary, constitutes an important direction for future work.
Another threat to external validity is the lack of evaluation in production environments.
Our experiments use public benchmarks under controlled settings and may not capture proprietary repository contexts, development workflows, or other practical constraints encountered in industry.
Moreover, the unavailability of industrial systems precludes direct comparison under a common evaluation protocol.
Therefore, our findings may not fully generalize to real-world deployments.
We further discuss how \TECH{} complements production and agentic code review systems, as well as the methodological role of our controlled evaluation, in Section~\ref{sec:industrial_landscape}.
Finally, a further threat to external validity is the limited model scope. Specifically,
our study fine-tunes LLMs with approximately 7B parameters using LoRA and does not include larger or proprietary models such as GPT-4o due to computational and budget constraints.
We consider this work a foundation
and identify extending \TECH{} to larger and more advanced models as an important direction for future research.

\textbf{Construct Validity}.
The primary threat in human evaluation of comment quality is potential bias arising from subjective judgment.
To mitigate this, we recruited two independent participants with substantial software development experience who were not involved in the authorship of this paper.
Moreover, following established practice, we systematically assessed their consistency and comprehension using the inter-rater agreement metric (i.e., Cohen’s Kappa coefficient) during the manual evaluation.
LLM-assisted evaluation may be affected by potential bias toward specific approaches and stochastic variation in LLM judgments. We mitigate these threats by anonymizing the evaluated approaches and setting the temperature to 0.
Furthermore, the choice of review taxonomy may affect rule categorization and the evaluation results.
Prior studies have proposed taxonomies for different purposes, including characterizing defects~\cite{mantyla2008types}, review-induced changes~\cite{beller2014modern}, and human review comments~\cite{turzo2024what}. We adopt the BitsAI-CR taxonomy because it was developed specifically for automated code review, represents review knowledge as operational rules, and is grounded in large-scale industrial practice. Nevertheless, no single taxonomy can capture all review concerns, and alternative taxonomies may produce different category boundaries and results.
Another threat concerns whether the reward function fully represents code-review quality.
Because review comment generation is open-ended, a single historical comment captures only one valid review intent, while the lexical and semantic similarity signals used in our reward may under-reward valid alternatives.
Future work should investigate learned or preference-grounded reward models using developer judgments and, where available, environment-grounded signals such as downstream revisions, review acceptance, or executable validation.
A further threat concerns the reliability of the LLM-assisted ground-truth annotations. Because fully manual annotation by domain experts is impractical at this scale, we used DeepSeek-V3, which may introduce hallucinations or misclassifications~\cite{sghaier2025harnessing}.
A manual sanity check of 384 randomly sampled test instances confirmed that 351 (91.41\%) had correct annotations.
To assess sensitivity to this noise, we compared the results on all 384 sampled instances with those on the 351 human-verified instances.
The sensitivity analysis produced broadly consistent metric values and overall performance trends, indicating that the main findings are robust within the human-verified subset.
Detailed results are available in our replication package~\cite{rlreviewer_replication_package}.

\section{Conclusion}
\label{conclusion}
In this paper, we present \TECH{}, an RL-based framework for code review comment generation that overcomes key limitations of prior prompting-based and customized approaches, which often overlook issue localization and rule categorization.
Extensive experiments on large-scale datasets show that \TECH{} consistently surpasses state-of-the-art baselines in review-line localization, rule categorization accuracy, and multiple text-quality metrics, demonstrating its overall effectiveness.
We further investigate reward design for RL and find that combining syntactic and semantic estimates of comment quality leads to a more effective and reliable reward signal, while sequence-level RL optimization consistently outperforms multi-task SFT with aligned objective weights.
Human and LLM-assisted evaluation corroborates these findings, confirming both the quality and practical usefulness of the comments produced by \TECH{}.
Furthermore, on a newly collected, temporally independent test set, \TECH{} maintains its advantage over all baselines on all four automatic metrics and over all four evaluated baselines in the LLM-assisted evaluation, further supporting its generalizability to unseen code-review data.
Finally, our work suggests several promising directions for future research, including developing finer-grained issue typologies beyond the current taxonomy, extending review beyond isolated code changes to class-level reasoning, and integrating external signals (e.g., repository documentation and historical context) to enable more accurate and context-aware automated code review.

\begin{acks}
This work was supported by (1) the National Natural Science Foundation of China (Grant No. 62322208) and (2) JSPS for the KAKENHI grants (JP26K21198).
\end{acks}

\bibliographystyle{ACM-Reference-Format}
\bibliography{ref}

\end{document}